\documentclass[letterpaper,twocolumn,10pt]{article}
\usepackage{usenix2019_v3}

\usepackage{hyperref}
\usepackage{gensymb}
\usepackage[normalem]{ulem}
\usepackage{xcolor}
\usepackage{amsmath,amsfonts}
\makeatletter
\g@addto@macro\normalsize{%
  \setlength\abovedisplayskip{4pt}%
  \setlength\belowdisplayskip{4pt}%
  \setlength\abovedisplayshortskip{2pt}%
  \setlength\belowdisplayshortskip{4pt}}
\makeatother
\usepackage{algorithmic}
\usepackage{graphicx}
\usepackage{textcomp}
\usepackage{enumitem}
\usepackage{listings}
\usepackage{subcaption}
\usepackage[compact,small]{titlesec}
\usepackage{soul}
\usepackage{comment}
\usepackage{tikz}
\usetikzlibrary{arrows.meta,calc,decorations.pathreplacing}
\usepackage{nicematrix}
\usepackage{xspace}
\usepackage{array}
\usepackage{colortbl}
\usepackage{multirow}
\usepackage{makecell}
\usepackage{comment}
\usepackage{booktabs}
\hypersetup{
    unicode=true,
    bookmarksnumbered=true,
    colorlinks=true,
    linkcolor={red!70!black},
    citecolor={red!70!black},
    urlcolor={blue!70!black},
    pdfborder={0 0 0}
}
\usepackage[capitalize,nameinlink]{cleveref}
\newcommand{\sectioncref}[1]{%
  \crefformat{#1}{\S##2##1##3}%
  \Crefformat{#1}{\S##2##1##3}%
  \crefrangeformat{#1}{\S\S##3##1##4--##5##2##6}%
  \Crefrangeformat{#1}{\S\S##3##1##4--##5##2##6}%
  \crefmultiformat{#1}{\S\S##2##1##3}{ and~##2##1##3}{, ##2##1##3}{, and~##2##1##3}%
  \Crefmultiformat{#1}{\S\S##2##1##3}{ and~##2##1##3}{, ##2##1##3}{, and~##2##1##3}%
}
\sectioncref{section}
\sectioncref{subsection}
\sectioncref{subsubsection}
\crefname{figure}{Fig.}{Figs.}
\Crefname{figure}{Fig.}{Figs.}
\crefname{subfigure}{Fig.}{Figs.}
\Crefname{subfigure}{Fig.}{Figs.}
\usepackage{flushend}
\usepackage{pifont}

\usepackage[
  backend=biber,
  style=numeric-comp,
  minalphanames=3,
  isbn=false,
  sortcites=true,
  sorting=anyt,
  abbreviate=false,
  url=false,
  doi=false,
  maxnames=99,
  minbibnames=3,
  maxbibnames=999]{biblatex}

\newcommand{\sysname}{FlashFix\xspace}
\newcommand{\sysnameshort}{vCCL\xspace}

\definecolor{badgeAmber}{HTML}{F2B705}
\definecolor{badgeRed}{HTML}{B5432F}
\DeclareRobustCommand{\figbadge}[3]{\tikz[baseline=(X.base)]\node[circle,fill=#1,text=#2,
  inner sep=0pt,minimum size=1.9ex,font=\bfseries\scriptsize](X){#3};}
\newcommand{\mirrorstep}[1]{(\figbadge{badgeAmber}{black}{#1})}
\newcommand{\recstep}[1]{(\figbadge{badgeRed}{white}{#1})}

\newcommand{\myparagraph}[1]{\vspace{\smallskipamount}\noindent\textbf{#1.\xspace}}

\newcommand{\eg}{\emph{e.g.,}\xspace}

\newcommand{\etal}{\emph{et al.}\xspace}
\newcommand*{\rom}[1]{\uppercase\expandafter{\romannumeral #1\relax}}

\newif\ifshowcomment
\showcommenttrue

\ifshowcomment
    \newcommand{\gohar}[1]{{\color{blue}[GI: #1]}}
    \newcommand{\ankit}[1]{{\color{purple}[AB: #1]}}
    \newcommand{\todo}[1]{{\color{red}[TODO: #1]}}
    \newcommand{\new}[1]{{\color{blue}#1}}
    \newcommand{\cut}[1]{{\color{red}\let\cutcite\cite\renewcommand{\cite}[1]{\mbox{\cutcite{##1}}}\sout{#1}}}
\else
    \newcommand{\gohar}[1]{\ignorespaces}
    \newcommand{\ankit}[1]{\ignorespaces}
    \newcommand{\todo}[1]{\ignorespaces}
    \newcommand{\new}[1]{\ignorespaces}
    \newcommand{\cut}[1]{#1}
\fi

\makeatletter
\patchcmd{\@maketitle}{\vbox to 2.5in}{\vbox to 1.0in}{}{\PackageWarning{paper}{title block patch failed}}
\makeatother

\begin{document}

\title{\sysname: Live Failure Recovery for Distributed Training via Node Hot-Swapping}

\author{
\textnormal{
Gohar Irfan Chaudhry \quad
Ankit Bhardwaj$^{\dagger}$} \\
MIT CSAIL \quad $^{\dagger}$Tufts University
}

\maketitle

\begin{abstract}
This paper presents \sysname, a failure recovery system for large-scale training
that fails over to hot standbys instead of restarting the job.
Existing systems reduce the cost of either checkpointing training state or
restarting the training job.
Yet each failure still leaves tens of thousands of GPUs stalled for minutes.
\sysname avoids both costs by keeping up-to-date training replicas on the
standby nodes that operators already provision, and by failing over to them.

To keep the replicas up to date, \sysname uses SmartNICs to mirror reduced
gradients to the standbys off the GPUs' critical path, so that each standby
applies the same optimizer updates as the training nodes.
A failure that interrupts a step, however, can leave the standby and the
surviving nodes with inconsistent training state.
\sysname exploits the reversibility of optimizers such as Adam to undo the
interrupted step and return all nodes to a consistent state.
It hot-swaps the standby into the running job, repairing only the peer
connections affected by the failure.
Training thus resumes at full capacity without restoring a checkpoint or
restarting the job.
Across six vision and language models, \sysname recovers from a failure in
0.4--14.1~s, 3.2--38$\times$ faster than existing systems, while adding less
than 4\% overhead to failure-free training.
\end{abstract}

\section{Introduction}
\label{sec:intro}

Training frontier models requires tens of thousands of GPUs working
collectively for months~\cite{llama3}.
At this scale, failures are frequent.
Meta reported 419 unexpected interruptions during 54 days of Llama~3
pre-training on 16K GPUs, about one every three hours~\cite{llama3}.
As jobs grow to 100K GPUs and beyond, the mean time between failures drops to 14
to 18 minutes~\cite{hsdp,kokolis}.
Because training is synchronous, a single node failure stalls the entire job.
To replace failed nodes, operators provision standbys~\cite{sparing}, with
Alibaba reserving 6\% of the GPUs in each network segment for this
purpose~\cite{hpn}.
These standbys sit idle during normal training.
Upon failure, a standby replaces the failed node, and training is restarted.

Today, failure recovery involves stopping all the training nodes and restarting
them from the latest checkpoint.
\emph{Restoring} from a checkpoint is necessary because the standby lacks the
training state, and a failure may leave the surviving nodes in inconsistent
states.
However, this clean-slate \emph{restart} leaves GPUs idle while each node tears
down and re-creates communication groups~\cite{nccl}, warms up CUDA
kernels~\cite{trainmover}, and re-initializes model and optimizer states.
Subsequently, training must also recompute the steps lost since the last
checkpoint.
These overheads end up dominating at scale, where a job spends more time on
recovery than on training~\cite{hsdp}.

Prior work treats maintaining the training state and restarting the training job
as separate problems, although both must be addressed in tandem to resume training
quickly. 
Making checkpointing cheaper allows jobs to checkpoint more frequently, leaving
only a few steps to recompute upon
failure~\cite{checkfreq,gemini,bytecheckpoint,checkmate}.
Yet, even with a checkpoint at every step, the job must restore the training
state and restart its processes, with the restart alone taking minutes at
scale~\cite{trainmover}.
Conversely, pre-initializing a standby avoids the job-wide
restart~\cite{trainmover}, but the job must still restore a checkpoint and
recompute the steps taken since it was saved.
Combining frequent checkpointing with a pre-initialized standby eliminates most
recomputation and restart overheads, but does not address the cost of moving the
training state upon failure.
At scale, restoring even an in-memory checkpoint involves transferring terabytes
of training state across nodes~(12 - 14 bytes per parameter~\cite{zero}), while
every GPU in the job waits for the transfer to complete.

This paper avoids these overheads by using a standby to replace the
failed node and resume training at full capacity.
It does so without maintaining and restoring checkpoints or restarting
the training job.
Our three insights about distributed training make this possible.
First, maintaining a synchronous replica does not require transferring full
training state at every step.
In pure and hybrid data-parallel training, each node updates its state from its
previous state and the reduced gradients.
These gradients already cross the network between the training nodes, so a
standby that receives a copy of them stays in sync by applying the same update.
Second, widely used optimizers such as Adam and AdamW are algebraically
reversible, allowing nodes to undo an interrupted training step and return to a
consistent state without a checkpoint.
Third, collectives use sparse communication topologies such as rings, where each
node communicates only with its neighbors.
Replacing a failed node therefore requires reconnecting only its neighbors to
the standby, without re-creating the communication group or restarting
training on all the nodes.

Building on these insights, we present \sysname, a failure recovery system
that uses primary-backup replication~\cite{primary-backup,chain-replication} to
enable seamless failover to hot standbys.
Since data-parallel~(DP) replicas maintain identical training state, a single
standby suffices to back an entire DP group.
After failover, training resumes at full capacity, unlike approaches that
continue on the surviving nodes at reduced
capacity~\cite{oobleck,recycle,hsdp}.
Coupled with our resumable dataloader, this failover keeps training on
the same trajectory as a failure-free run.

Realizing this design correctly and efficiently requires addressing three key
challenges.
First, the standby does not participate in gradient synchronization,
so the reduced gradients must be copied to it at every step without
slowing the training nodes.
\sysname uses SmartNICs to mirror these gradients off the GPUs'
critical path and adaptively interleave their delivery with training
traffic, adding less than 4\% overhead to training even on a modest 100~Gb/s
network.
Second, algebraically reversing an update does not necessarily
recover the original values because of floating-point rounding.
\sysname records the differences between the recovered and original
values, using at most 4\% of the training state size,
and applies them as corrections to undo the interrupted step exactly
(\Cref{sec:eval}).
Third, collective communication libraries~(CCLs) such as NCCL~\cite{nccl} fix
the membership of a communication group at initialization, so replacing a
failed node requires re-creating the group on every node.
\sysname introduces \sysnameshort, a new layer beneath the CCL that
virtualizes group membership, decoupling each logical member from the
physical node that holds it.
Replacing a failed node then involves rebinding its membership
to the standby and reconnecting only its neighbors, taking only several milliseconds even at scale.

We implement \sysname on PyTorch, NCCL, and BlueField-3 SmartNICs, and
evaluate it on six vision and language models against six existing systems.
\sysname recovers from a node failure in 0.4--14.1~s, which is
3.2--38$\times$ faster than these systems, while adding less than 4\%
overhead to failure-free training.
With failures every 14 minutes, \sysname spends 96\% of the job's GPU time on
productive training, compared with 71\% for the best existing approach.

In summary, this paper makes the following contributions:
\begin{enumerate}[noitemsep,nosep]
  \item An analysis of failure recovery in large-scale training,
    showing that eliminating either checkpoint-restore or training
    restart overhead alone leaves significant goodput on the table~(\Cref{sec:bg});
  \item The design of \sysname, which introduces failover to a hot
    standby as a new point in the failure recovery design space,
    eliminating both overheads while retaining full training
    capacity (\Cref{sec:design});
  \item An implementation of \sysname on PyTorch, NCCL, and BlueField-3
    SmartNICs (\Cref{sec:impl});
  \item An evaluation showing that \sysname recovers from failures
    significantly faster than existing systems, without noticeably
    slowing down normal training (\Cref{sec:eval}).
\end{enumerate}

\sysname code will be available publicly upon publication.

\section{Background and Motivation}
\label{sec:bg}

Training a large model requires processing huge amounts of data, which would
take impractically long on a single GPU.
To accelerate training, data parallelism (DP) distributes the workload across
tens of thousands of GPUs~\cite{llama3}.
Each GPU holds a replica of the model and processes a different subset of the
training data.
In each training step, GPUs compute gradients through forward and backward
passes, reduce them across their DP group using a collective operation such as
all-reduce, and apply the same optimizer update.
Each GPU thus derives its new model and optimizer states from its previous
states and the reduced gradients.

When a model exceeds the memory capacity of a single GPU, DP is combined with
model parallelism, which partitions the model across GPUs~\cite{megatron}.
Pipeline parallelism (PP) partitions the model's layers into
stages~\cite{pipedream}, while tensor parallelism (TP) partitions the weights
and computation within each layer.
In hybrid training, each model partition is replicated across a DP
group~\cite{megatron-sc21}.
GPUs holding the same partition reduce their gradients and apply identical
optimizer updates, while GPUs holding different partitions exchange
activations and gradients during forward and backward passes.

\subsection{Failure Recovery in Large-Scale Training}
\label{sec:bg:recovery}

Large-scale training runs step-synchronously, so a single node failure stalls
the entire job.
Such failures are already frequent. Llama~3 pre-training on 16K GPUs saw 419
unexpected interruptions in 54 days~\cite{llama3}.
They become more frequent as jobs scale. At a fixed per-node failure rate,
Meta projects one failure every 1.8~hours for a 16K-GPU job and one every
14~minutes for a 131K-GPU job~\cite{kokolis}.
Most failures stem from hardware faults (78\% in Llama~3
pre-training~\cite{llama3}), which often take the affected node out of service.
To resume training at full capacity, the job must replace the failed
node with a healthy one.
To support these replacements, operators provision spare GPU
capacity~\cite{sparing}.
For example, Alibaba reserves 6\% of GPUs in each network segment as
standbys~\cite{hpn}; ByteDance sizes its pool based on historical GPU
failure rates~\cite{bytedance}.

\begin{figure*}[t]
  \centering
    \begin{minipage}[t]{0.28\textwidth}
    \vspace{0pt}\centering
    \parbox[c][100pt][c]{\linewidth}{\centering
      \resizebox{\linewidth}{!}{
\begingroup%
\definecolor{ink}{gray}{0.15}\definecolor{train}{HTML}{C8C8C8}\definecolor{ckpt}{HTML}{2B2B2B}%
\definecolor{restore}{HTML}{D9534F}\definecolor{restart}{HTML}{F0A04B}\definecolor{recomp}{HTML}{F2D45C}%
\definecolor{accent}{HTML}{3F9B46}\definecolor{fail}{HTML}{FF0000}%
\begin{tikzpicture}[x=1pt,y=1pt,
  lbl/.style={text=ink,inner sep=0pt,fill=white,inner xsep=1pt},
  blk/.style={font=\rmfamily\fontsize{5.8}{6.5}\selectfont,text=white,inner sep=0pt},
  key/.style={font=\rmfamily\fontsize{6}{6.8}\selectfont,text=ink,anchor=west,inner sep=0pt},
  sm/.style={font=\rmfamily\itshape\fontsize{5.8}{6.5}\selectfont,inner sep=0pt}]
\fill[train] (0.00,47.40) rectangle (5.00,55.70);
\fill[train] (5.60,47.40) rectangle (10.60,55.70);
\fill[train] (11.20,47.40) rectangle (16.20,55.70);
\fill[ckpt] (16.80,47.40) rectangle (21.80,55.70);
\fill[train] (22.40,47.40) rectangle (27.40,55.70);
\fill[train] (28.00,47.40) rectangle (33.00,55.70);
\fill[restart] (34.00,47.40) rectangle (54.50,55.70);
\node[blk,text=ink] at (44.25,51.55) {Restart};
\fill[restore] (55.10,47.40) rectangle (76.10,55.70);
\node[blk,text=white] at (65.60,51.55) {Restore};
\fill[recomp] (76.70,47.40) rectangle (106.20,55.70);
\node[blk,text=ink] at (91.45,51.55) {Recompute};
\fill[train] (106.80,47.40) rectangle (111.80,55.70);
\fill[train] (112.40,47.40) rectangle (117.40,55.70);
\fill[train] (0.00,31.60) rectangle (5.00,39.90);
\fill[ckpt] (5.00,31.60) rectangle (6.30,39.90);
\fill[train] (6.72,31.60) rectangle (11.72,39.90);
\fill[ckpt] (11.72,31.60) rectangle (13.02,39.90);
\fill[train] (13.44,31.60) rectangle (18.44,39.90);
\fill[ckpt] (18.44,31.60) rectangle (19.74,39.90);
\fill[train] (20.16,31.60) rectangle (25.16,39.90);
\fill[ckpt] (25.16,31.60) rectangle (26.46,39.90);
\fill[train] (26.88,31.60) rectangle (31.88,39.90);
\fill[ckpt] (31.88,31.60) rectangle (33.18,39.90);
\fill[restart] (34.00,31.60) rectangle (54.50,39.90);
\node[blk,text=ink] at (44.25,35.75) {Restart};
\fill[restore] (55.10,31.60) rectangle (76.10,39.90);
\node[blk,text=white] at (65.60,35.75) {Restore};
\fill[train] (76.70,31.60) rectangle (81.70,39.90);
\fill[ckpt] (81.70,31.60) rectangle (83.00,39.90);
\fill[train] (83.42,31.60) rectangle (88.42,39.90);
\fill[train] (0.00,15.80) rectangle (5.00,24.10);
\fill[ckpt] (5.00,15.80) rectangle (6.30,24.10);
\fill[train] (6.72,15.80) rectangle (11.72,24.10);
\fill[ckpt] (11.72,15.80) rectangle (13.02,24.10);
\fill[train] (13.44,15.80) rectangle (18.44,24.10);
\fill[ckpt] (18.44,15.80) rectangle (19.74,24.10);
\fill[train] (20.16,15.80) rectangle (25.16,24.10);
\fill[ckpt] (25.16,15.80) rectangle (26.46,24.10);
\fill[train] (26.88,15.80) rectangle (31.88,24.10);
\fill[ckpt] (31.88,15.80) rectangle (33.18,24.10);
\fill[restore] (34.00,15.80) rectangle (55.00,24.10);
\node[blk,text=white] at (44.50,19.95) {Restore};
\fill[train] (55.60,15.80) rectangle (60.60,24.10);
\fill[ckpt] (60.60,15.80) rectangle (61.90,24.10);
\fill[train] (62.32,15.80) rectangle (67.32,24.10);
\fill[train] (0.00,0.00) rectangle (5.00,8.30);
\fill[train] (5.60,0.00) rectangle (10.60,8.30);
\fill[train] (11.20,0.00) rectangle (16.20,8.30);
\fill[train] (16.80,0.00) rectangle (21.80,8.30);
\fill[train] (22.40,0.00) rectangle (27.40,8.30);
\fill[train] (28.00,0.00) rectangle (33.00,8.30);
\fill[accent] (34.00,0.00) rectangle (37.00,8.30);
\fill[train] (37.60,0.00) rectangle (42.60,8.30);
\fill[accent!55] (0,-3.6) rectangle (33.40,-1.6);
\draw[fail,line width=1pt] (33.70,-4.6) -- (33.70,70.70);
\node[lbl,font=\rmfamily\bfseries\fontsize{6}{6.8}\selectfont,anchor=south east] at (32.50,65.00) {Failure};
\draw[decorate,decoration={brace,amplitude=2pt},ink,line width=.4pt] (35.00,63.30) -- (106.20,63.30) node[midway,above=2.6pt,font=\rmfamily\bfseries\fontsize{6}{6.8}\selectfont,text=ink,inner sep=0pt] {Time to recover};
\node[lbl,font=\rmfamily\fontsize{6}{6.8}\selectfont,anchor=south west] at (-1,56.60) {Checkpoint/restart};
\node[lbl,font=\rmfamily\fontsize{6}{6.8}\selectfont,anchor=south west] at (-1,40.80) {+ frequent checkpoints};
\node[lbl,font=\rmfamily\fontsize{6}{6.8}\selectfont,anchor=south west] at (-1,25.00) {+ pre-initialized standby};
\node[lbl,font=\rmfamily\bfseries\fontsize{6}{6.8}\selectfont,anchor=south west] at (-1,9.20) {Hot standby};
\draw[accent,line width=.45pt] (35.50,8.30) -- (35.50,11.70) -- (42.00,11.70);
\node[sm,text=accent,anchor=west] at (43.00,11.70) {failover};
\node[key,anchor=east] (k3) at (119.40,3.4) {Standby in sync};
\node[key,anchor=west] (k1) at ($(k3.west)+(0,15.6)$) {Training step};
\node[key,anchor=west] (k2) at ($(k3.west)+(0,7.8)$) {Checkpoint};
\fill[train] ([xshift=-8pt,yshift=-2.8pt]k1.west) rectangle ([xshift=-3pt,yshift=2.8pt]k1.west);
\fill[ckpt] ([xshift=-6.4pt,yshift=-2.8pt]k2.west) rectangle ([xshift=-4.6pt,yshift=2.8pt]k2.west);
\fill[accent!55] ([xshift=-9pt,yshift=-1pt]k3.west) rectangle ([xshift=-2pt,yshift=1pt]k3.west);
\draw[draw={rgb,255:red,85;green,85;blue,85},line width=.4pt]
  ($(k3.west |- k1.north)+(-10.5pt,1.6pt)$) rectangle ($(k3.south east)+(1.6pt,-1.6pt)$);
\draw[-{Stealth[length=3pt]},ink,line width=.4pt] (0,-7.2) -- (98.20,-7.2) node[right,font=\rmfamily\fontsize{6}{6.8}\selectfont,text=ink,inner sep=1pt] {Time};
\end{tikzpicture}%
\endgroup}}
    \captionof{figure}{Relative failure recovery overheads of four
      approaches over the same number of training steps.}
    \label{fig:stalls}
  \end{minipage}\hfill
    \begin{minipage}[t]{0.34\textwidth}
    \vspace{0pt}\centering
    \parbox[c][100pt][c]{\linewidth}{\centering
      \resizebox{\linewidth}{!}{
\definecolor{dsInk}{gray}{0.15}\definecolor{dsMuted}{gray}{0.38}\definecolor{dsFaint}{gray}{0.66}%
\definecolor{dsCell}{gray}{0.955}\definecolor{dsTrack}{gray}{0.84}\definecolor{dsAbsent}{gray}{0.915}%
\definecolor{dsGood}{HTML}{DCEFD9}\definecolor{dsRule}{gray}{0.78}\definecolor{dsRestore}{HTML}{D9534F}\definecolor{dsRestart}{HTML}{F0A04B}\definecolor{dsRecomp}{HTML}{F2D45C}%
\providecommand{\ovbar}{}%
\renewcommand{\ovbar}[5]{\tikz[x=1pt,y=1pt,baseline=0pt]{%
  \ifnum#2=0 \fill[dsAbsent] (0,0) rectangle (#5,8.2);%
    \node[font=\rmfamily\fontsize{7}{8}\selectfont,text=dsFaint,anchor=west,inner sep=0pt] at (1.2,4.1) {#3};%
  \else \fill[dsTrack] (0,0) rectangle (#5,8.2);\fill[#1] (0,0) rectangle (#5*#2/3,8.2);%
    \node[font=\rmfamily\fontsize{7}{8}\selectfont,text=#4,anchor=west,inner sep=0pt] at (1.2,4.1) {#3};%
  \fi}}%
\providecommand{\ovex}{}%
\renewcommand{\ovex}[1]{{\fontsize{6.8}{8.4}\selectfont\color{dsMuted}#1}}%
\providecommand{\ovcell}{}%
\renewcommand{\ovcell}[4]{\begin{tabular}[c]{@{}l@{\hspace{2pt}}l@{}}%
  \begin{tabular}[c]{@{}l@{}}%
    \ovbar{dsRestart}{#1}{Restart}{dsInk}{35}\\[-1.6pt]%
    \ovbar{dsRestore}{#2}{Restore}{white}{35}\\[-1.6pt]%
    \ovbar{dsRecomp}{#3}{Recompute}{dsInk}{35}%
  \end{tabular} &
  \begin{tabular}[c]{@{}l@{}}#4\end{tabular}%
\end{tabular}}%
\color{dsInk}\fontsize{7.2}{7.6}\selectfont
\setlength{\tabcolsep}{1.8pt}\renewcommand{\arraystretch}{1}%
\begin{NiceTabular}{@{}c@{\hspace{1pt}}rll@{\hspace{1.5pt}}}[cell-space-limits=2pt]
\Block{3-1}{\rotate\textbf{\fontsize{7}{8}\selectfont State}}
  & Hot  & \ovcell{3}{2}{0}{\ovex{Checkmate~\cite{checkmate},}\\\ovex{TorchFT~\cite{torchft},}\\\ovex{JIT~\cite{jit}}}
         & \ovcell{0}{0}{0}{\ovex{\textbf{\sysname}}} \\
  & Warm & \ovcell{3}{2}{1}{\ovex{ByteRobust~\cite{bytedance},}\\\ovex{Gemini~\cite{gemini}}}
         & \ovcell{0}{2}{1}{\ovex{TrainMover~\cite{trainmover}}} \\
  & Cold & \ovcell{3}{3}{3}{\ovex{TorchElastic~\cite{torchelastic}}}
         & \multicolumn{1}{r@{\hspace{1.5pt}}}{{\setlength{\fboxsep}{1.6pt}\setlength{\fboxrule}{.4pt}\fcolorbox{dsMuted}{white}{\begin{tabular}[c]{@{}l@{}}%
             \ovbar{dsTrack!40!dsInk}{3}{}{dsInk}{16}~Paid\\[-1.6pt]%
             \ovbar{dsTrack!40!dsInk}{1}{}{dsInk}{16}~Reduced\\[-1.6pt]%
             \ovbar{dsTrack}{0}{}{dsInk}{16}~Absent\end{tabular}}}} \\
  & \rule{0pt}{4.5pt} & \Block[c]{}{Restart} & \Block[c]{}{Resume} \\[-3pt]
  & & \Block{1-2}{\textbf{\fontsize{7}{8}\selectfont Process}} & \\
\CodeAfter
  \tikz{\draw[dsRule,line width=.4pt] (1-|4) -- (4-|4)  (2-|3) -- (2-|5)  (3-|3) -- (3-|5)  (1-|3) -- (1-|5) -- (4-|5);
        \draw[dsInk,line width=.6pt] (1-|3) -- (4-|3) -- (4-|5);}
\end{NiceTabular}%
}}
    \captionof{table}{Qualitative comparison of recovery overheads by training state readiness (rows) and process
    restart strategy (columns).}
    \label{tab:existing}
  \end{minipage}\hfill
  \begin{minipage}[t]{0.33\textwidth}
    \vspace{0pt}\centering
    \newcommand{\goodputmark}[4]{%
      \node[anchor=#3] at (#1,#2) {#4\,h~\cite{kokolis}};}%
    \newcommand{\goodputref}[4]{%
      \node[anchor=#3] at (#1,#2) {#4\,h};}%
    \parbox[c][100pt][c]{\linewidth}{\centering
      \begin{tikzpicture}
        \node[anchor=south west,inner sep=0pt] (plot) at (0,0) {%
          \includegraphics[width=\linewidth]{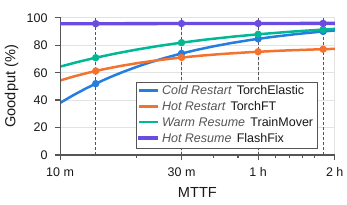}};
        \begin{scope}[x={(plot.south east)},y={(plot.north west)},
            every node/.style={inner sep=0pt,text=black!67,
              font=\sffamily\fontsize{6.67}{7.5}\selectfont}]
          \input{figures/plots/goodput/marks}
        \end{scope}
      \end{tikzpicture}}
    \captionof{figure}{Goodput versus mean time to failure (MTTF).
    Dashed lines mark reference MTTFs.}
    \label{fig:goodput}
  \end{minipage}
\end{figure*}

With conventional failure recovery, bringing in a standby incurs three
overheads~(top row of \Cref{fig:stalls}).
To resume training, all nodes must \emph{restart} their training
processes and \emph{restore} their training state from the latest
checkpoint, after which the job must \emph{recompute} the training
steps lost since that checkpoint.
The restart is needed because communication groups have fixed
membership~\cite{nccl} and must be re-created on all nodes to
accommodate the standby.
Restarting also discards outstanding CUDA kernels, which cannot
generally be canceled once queued for execution.
The restore is needed both to supply the standby with the training
state and to reconcile the potentially inconsistent states of the
surviving nodes.
Since checkpointing incurs overhead, jobs checkpoint infrequently,
leaving many training steps to recompute after a restore.

\subsection{Reducing Training Stalls}
\label{sec:bg:breakdown}

Existing approaches reduce these overheads one at a time.

\paragraph{Reducing recomputation overheads.}
Recomputing fewer steps requires checkpointing more often, but
conventional checkpointing stalls training while it copies the training
state out of GPU memory and writes it to stable storage.
Existing systems shorten these stalls by overlapping checkpointing with
training~\cite{checkfreq,bytecheckpoint}, by writing less state through
differential checkpointing and quantization~\cite{checknrun}, or by
storing checkpoints in the memory of peer nodes~\cite{gemini}.
FlowCheck and Checkmate avoid copying the training state altogether by
maintaining a CPU replica that applies gradients mirrored in the
network~\cite{flowcheck,checkmate}.
With a checkpoint at every step, as in Gemini, FlowCheck, and Checkmate,
only a few training steps remain to recompute after a failure
(second row of \Cref{fig:stalls}).

\paragraph{Reducing process restart overheads.}
A restart repeats the kernel warm-up and communicator initialization on
every node~\cite{torchelastic}, which motivates systems to keep the
surviving processes running.
Some continue training on the surviving nodes alone, trading the one-time
restart overhead for a sustained reduction in training
throughput~\cite{oobleck,recycle,bamboo,hsdp}.
Others retain the full capacity with a \emph{resume}, replacing the
failed node with a pre-initialized standby and reconnecting only the
failed node's links~\cite{trainmover} (third row of
\Cref{fig:stalls}).

\paragraph{Reducing state restore overheads.}
Restoring the training state from remote storage is slow, motivating
systems to keep the state closer to where it is needed upon failure.
Rather than leaving the state \emph{cold} on remote storage, some systems
keep it \emph{warm} as a checkpoint in the memory of peer
nodes~\cite{gemini,bytedance}.
Others keep it \emph{hot} in a live replica, either a data-parallel
peer~\cite{jit,torchft} or the CPU replica~\cite{flowcheck,checkmate}.

\subsection{Limitations of Existing Approaches}
\label{sec:bg:limitation}

\Cref{tab:existing} organizes these approaches by how ready the training
state is at a failure and by whether the job's processes restart or
resume.
No existing approach avoids all three overheads.
In particular, every one of them still restores: however close the
training state is kept, it must be transferred to the standby, and to any
surviving node left inconsistent, before training can resume.
At scale, this transfer incurs long stalls, as many nodes move large
amounts of data over the network and contend for the same checkpoint
source.
Even a short stall wastes substantial GPU hours because it idles every GPU
in the job, and these stalls recur more frequently as jobs grow.

\paragraph{Impact of overheads at scale.}
\Cref{fig:goodput} quantifies the cost of these remaining overheads as a
job's failures become more frequent.
We report \emph{goodput}, the fraction of the job's GPU time that advances
training, excluding per-step overhead, checkpoint stalls, recovery
downtime, and recomputation.
We compare four design points of \Cref{tab:existing}, each represented by
one system: cold restart by TorchElastic~\cite{torchelastic}, hot restart
by TorchFT~\cite{torchft}, warm resume by TrainMover~\cite{trainmover},
and hot resume by \sysname, which we introduce next.
We use Meta's model of goodput under failures~\cite{kokolis}, adding each
approach's per-step overhead, and checkpoint at the interval that maximizes
goodput~\cite{young,daly}.
We measure the costs on our testbed, except process restart and checkpoint
loading, which grow with the job and we take from an 8K-GPU
production job~\cite{trainmover}.

At 6.5~failures per 1{,}000 node-days~\cite{kokolis}, a 16K-GPU job fails
every 1.8~hours, and cold restart and warm resume already lose 9--10\% of its
GPU time.
At the same rate, a 131K-GPU job fails every 0.23~hours, and no existing
approach delivers more than 71\% goodput, with 52\% for cold restart, 61\% for
hot restart, and 71\% for warm resume.
Checkpointing more often does not close this gap. Even if checkpoints were
free and taken at every step, cold restart and warm resume would reach only
63\% and 89\%, as each failure still stalls the entire job for a
restart or a restore.
Hot restart takes no checkpoints, but its per-step coordination slows
training by 26\% in our measurements, capping its goodput at 79\% even
without failures.
In contrast, a hot resume sustains 96\% goodput across this range, losing
only the cost of keeping its standbys in sync.

\subsection{Opportunity: Node Hot-Swapping}
\label{sec:bg:opportunity}

The stalls that remain in existing approaches arise because the replacement node
is prepared after a failure.
Yet operators already provision standby nodes that sit idle until a
failure~\cite{sparing}.
Rather than waiting for a failure to prepare these nodes, \sysname maintains
them as \emph{hot standbys} with up-to-date training state and initialized
processes.
Upon failure, \sysname \emph{hot-swaps} a standby into the running job in
place of the failed node, without restoring the training state or
restarting the job's processes.
To our knowledge, \sysname is the first system to enable node
hot-swapping for large-scale training.

Three insights let a hot swap do the work of the restore and the restart
without stalling the job.
First, the standby holds the current training state because it applies
each step's reduced gradients, as the training nodes do.
Second, a failure can leave the surviving nodes inconsistent only in the
interrupted step, which they undo because widely used optimizers are
algebraically reversible, leaving just that step to recompute.
Finally, the communication groups admit the standby by reconnecting
only the failed node's neighbors, because collectives use sparse
topologies such as rings.

\section{Design}
\label{sec:design}

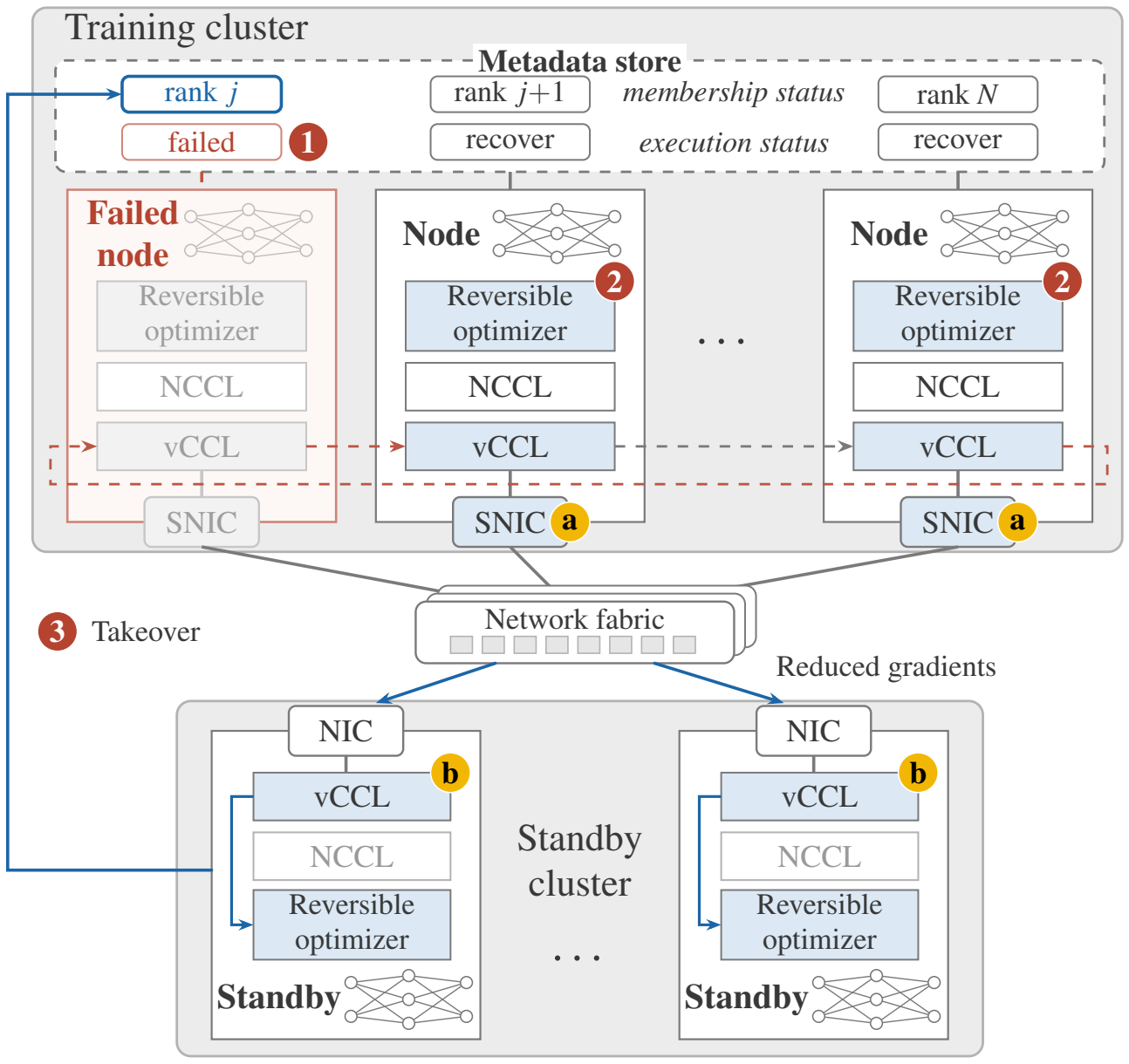
\begin{figure}[t]
  \centering
\begingroup%
\def\modelink{archContext}\def\modelfill{white}%
\definecolor{archAccent}{HTML}{1B66A8}%
\definecolor{sysfill}{HTML}{DCE9F5}%
\definecolor{sysedge}{gray}{0.48}%
\definecolor{fail}{HTML}{B5432F}%
\definecolor{failfill}{HTML}{FDF7F5}%
\definecolor{frame}{HTML}{ECECEC}%
\definecolor{quiet}{gray}{0.70}%
\definecolor{quiettext}{gray}{0.22}%
\definecolor{archInk}{gray}{0.22}%
\definecolor{archContext}{gray}{0.48}%
\newcommand{\onenode}[2]{%
\begin{scope}[xshift=#1,yshift=6.5cm]
\ifnum#2=0
  \def\edge{archContext}\def\ink{archInk}\def\tint{sysfill}\def\tedge{sysedge}\def\bg{white}\def\ttl{archInk}\def\nedge{archContext}\def\dim{quiettext}\def\bw{.55pt}\def\sfill{sysfill}\def\sedge{sysedge}
\else
  \def\edge{fail!65}\def\ink{black!38}\def\tint{black!5}\def\tedge{black!22}\def\bg{failfill}\def\ttl{fail}\def\nedge{black!22}\def\dim{black!38}\def\bw{.65pt}\def\sfill{black!5}\def\sedge{black!22}
\fi
\draw[draw=\edge,fill=\bg,line width=\bw] (0,-.1) rectangle (2.7,3.24);
\node[font=\rmfamily\bfseries,text=\ttl,align=center] at (.66,2.8) {\ifnum#2=0 Node\else Failed\\node\fi};
\ifnum#2=0 \else \def\modelink{black!25}\def\modelfill{failfill}\fi \pic at (1.82,2.8) {model};
\draw[draw=\tedge,fill=\tint,line width=.5pt] (.3,1.62) rectangle (2.4,2.32);
\node[align=center,text=\ink,font=\rmfamily\fontsize{8.5}{10}\selectfont]
  at (1.35,1.97) {Reversible\\optimizer};
\draw[draw=\nedge,fill=white,line width=.5pt] (.3,1.02) rectangle (2.4,1.50);
\node[text=\dim] at (1.35,1.26) {NCCL};
\draw[draw=\tedge,fill=\tint,line width=.5pt] (.3,.42) rectangle (2.4,.90);
\node[text=\ink] at (1.35,.66) {vCCL};
\draw[draw=\nedge,line width=.9pt] (1.35,.42) -- (1.35,.15);
\node[draw=\sedge,fill=\sfill,rounded corners=2pt,line width=.6pt,text=\dim,
  minimum width=1.15cm,minimum height=.5cm] at (1.35,-.1) {SNIC};
\end{scope}}%
%
\newcommand{\onestandby}[2]{%
\begin{scope}[xshift=#1,yshift=.3cm]
\draw[draw=archContext,fill=white,line width=.55pt] (0,.3) rectangle (2.7,3.4);
\node[draw=archContext,fill=white,rounded corners=2pt,line width=.6pt,text=quiettext,
  minimum width=1.15cm,minimum height=.5cm] at (1.35,3.4) {NIC};
\draw[draw=archContext,line width=.9pt] (1.35,3.15) -- (1.35,2.98);
\draw[ln,add] (.42,2.5) rectangle (2.4,2.98);
\node at (1.41,2.74) {vCCL};
\draw[draw=black!30,fill=white,line width=.5pt] (.42,1.9) rectangle (2.4,2.38);
\node[text=black!40] at (1.41,2.14) {NCCL};
\draw[ln,add] (.42,1.1) rectangle (2.4,1.8);
\node[align=center,font=\rmfamily\fontsize{8.5}{10}\selectfont] at (1.41,1.45)
  {Reversible\\optimizer};
\draw[draw=archAccent,line width=.8pt,-{Stealth[length=1.5mm]}]
  (.42,2.74) -- (.2,2.74) -- (.2,1.45) -- (.42,1.45);
\node[mir] at (2.4,2.98) {b};
\pic at (1.98,.7) {model};
\node[font=\rmfamily\bfseries,text=archInk] at (.68,.7) {Standby};
\end{scope}}%
\noindent\resizebox{\linewidth}{!}{%
\begin{tikzpicture}[
  x=1cm,y=1cm,font=\rmfamily\fontsize{9}{10.5}\selectfont,text=archInk,
  ln/.style={draw=archContext,line width=.5pt},
  add/.style={fill=sysfill,draw=sysedge},
  thr/.style={line width=1pt,line cap=round},
  ours/.style={draw=archAccent,line width=.9pt,line cap=round,-{Stealth[length=1.6mm]}},
  small/.style={font=\rmfamily\fontsize{8.5}{10}\selectfont},
  letter/.style={font=\rmfamily\bfseries\fontsize{10}{12}\selectfont},
  pics/model/.style={code={
    \foreach \u in {-.17,.17}{
      \foreach \v in {-.24,0,.24}{
        \draw[\modelink,line width=.35pt] (-.58,\u) -- (0,\v);
        \draw[\modelink,line width=.35pt] (0,\v) -- (.58,\u);
      }
    }
    \foreach \x in {-.58,.58}{
      \foreach \y in {-.17,.17}{
        \filldraw[fill=\modelfill,draw=\modelink,line width=.4pt] (\x,\y) circle (.06);
      }
    }
    \foreach \y in {-.24,0,.24}{
      \filldraw[fill=\modelfill,draw=\modelink,line width=.4pt] (0,\y) circle (.06);
    }
  }}
]
\tikzset{num/.style={circle,draw=white,fill=archAccent,text=white,minimum size=.4cm,
  inner sep=0pt,font=\rmfamily\bfseries\fontsize{9}{9}\selectfont}}
\tikzset{rec/.style={num,fill=fail}}
\definecolor{amber}{HTML}{F2B705}\tikzset{mir/.style={num,fill=amber,text=black}}

\draw[draw=quiet,fill=frame,rounded corners=4pt,line width=.7pt]
  (-.35,6.1) rectangle (10.6,11.57);
\begin{scope}[yshift=-.28cm]
\node[anchor=west,text=quiettext,font=\rmfamily\fontsize{11}{13}\selectfont] at (-.15,11.62) {Training cluster};
\draw[draw=archContext,fill=white,dashed,line width=.7pt,rounded corners=3pt]
  (-.12,10.2) rectangle (10.42,11.32);
\node[text=archInk,fill=white,inner sep=1.5pt,font=\rmfamily\bfseries\fontsize{9}{10.5}\selectfont] at (5.15,11.32) {Metadata store};
\draw[draw=archAccent,fill=white,line width=.9pt,rounded corners=2pt]
  (.55,10.8) rectangle (2.15,11.16);
\node[text=archAccent,font=\rmfamily\fontsize{8.5}{10}\selectfont] (rj) at (1.35,10.98) {rank $j$};
\draw[draw=fail!65,fill=white,line width=.5pt,rounded corners=2pt]
  (.55,10.32) rectangle (2.15,10.68);
\node[text=fail,font=\rmfamily\fontsize{8.5}{10}\selectfont] at (1.35,10.5) {failed};
\draw[draw=fail!90,dashed,line width=.9pt] (1.35,10.2) -- (1.35,10.02);
\foreach \x/\r in {4.45/{j{+}1},8.95/N}{
  \draw[draw=archContext,fill=white,line width=.5pt,rounded corners=2pt]
    (\x-.8,10.8) rectangle (\x+.8,11.16);
  \node[text=archInk,font=\rmfamily\fontsize{8.5}{10}\selectfont] at (\x,10.98) {rank $\r$};
  \draw[draw=archContext,fill=white,line width=.5pt,rounded corners=2pt]
    (\x-.8,10.32) rectangle (\x+.8,10.68);
  \node[text=archInk,font=\rmfamily\fontsize{8.5}{10}\selectfont] at (\x,10.5) {recover};
  \draw[draw=archContext,line width=.9pt] (\x,10.2) -- (\x,10.02);
}
\node[text=quiettext,font=\rmfamily\itshape\fontsize{8.5}{10}\selectfont] at (6.7,10.98) {membership status};
\node[text=quiettext,font=\rmfamily\itshape\fontsize{8.5}{10}\selectfont] at (6.7,10.5) {execution status};
\node[rec] at (2.42,10.5) {1};
\end{scope}

\onenode{0cm}{1}
\onenode{3.1cm}{0}
\node[font=\Large] at (6.6,8.2) {$\cdots$};
\onenode{7.6cm}{0}
\foreach \x in {5.5,10.0}{ \node[rec] at (\x,8.82) {2}; }
\foreach \x in {5.05,9.55}{ \node[mir] at (\x,6.4) {a}; }

\draw[draw=fail!90,dashed,line width=.7pt,-{Stealth[length=1.6mm]}]
  (2.4,7.16) -- (3.4,7.16);
\draw[draw=archContext,dashed,line width=.7pt,-{Stealth[length=1.6mm]}]
  (5.5,7.16) -- (7.9,7.16);
\draw[draw=fail!90,dashed,line width=.7pt,-{Stealth[length=1.6mm]}]
  (10.0,7.16) -- (10.45,7.16) -- (10.45,6.78) -- (-.17,6.78) -- (-.17,7.16) -- (.3,7.16);

\draw[draw=archContext,line width=.9pt] (1.35,6.15) -- (4.3,5.6);
\draw[draw=archContext,line width=.9pt] (4.45,6.15) -- (5.0,5.6);
\draw[draw=archContext,line width=.9pt] (8.95,6.15) -- (5.9,5.6);
\foreach \k in {2,1}{
  \draw[draw=archContext,fill=white,rounded corners=3pt,line width=.5pt]
    (3.5+\k*.11,4.98+\k*.08) rectangle (6.7+\k*.11,5.6+\k*.08);
}
\node[draw=archContext,fill=white,rounded corners=3pt,line width=.6pt,
  minimum width=3.2cm,minimum height=.62cm] at (5.1,5.29) {};
\node[small,text=quiettext] at (5.1,5.43) {Network fabric};
\foreach \col in {0,...,7}{
  \draw[draw=quiet,fill=black!10,line width=.4pt]
    (3.85+\col*.32,5.08) rectangle ++(.22,.17);
}

\begin{scope}[yshift=.6cm]
\draw[draw=quiet,fill=frame,rounded corners=4pt,line width=.7pt]
  (1.1,.43) rectangle (9.2,4.0);
\onestandby{1.45cm}{1}
\onestandby{6.15cm}{0}
\node[align=center,text=quiettext,font=\rmfamily\fontsize{11}{13}\selectfont] at (5.15,2.4)
  {Standby\\cluster};
\node[font=\Large] at (5.15,1.4) {$\cdots$};
\end{scope}
\draw[ours] (4.3,4.98) -- (3.1,4.58);
\draw[ours] (5.9,4.98) -- (7.2,4.58);

\node[anchor=west,small] at (7.0,4.92) {Reduced gradients};

\draw[ours]
  (1.45,2.9) -- (-.6,2.9) -- (-.6,10.7) -- (.55,10.7);
\node[rec] at (-.1,5.3) {3};
\node[anchor=west,small] at (.12,5.3) {Takeover};
\end{tikzpicture}%
}%
\endgroup
  \caption{Architecture of \sysname and its recovery workflow.
    During training, SmartNICs (SNIC) forward the reduced
    gradients~\mirrorstep{a} to the standby, which applies
    them~\mirrorstep{b}.
    Upon a failure, the surviving nodes detect it through the shared
    metadata store~\recstep{1} and undo the interrupted step~\recstep{2}, and the
    standby takes over the failed node's rank~\recstep{3}.
    Blue shading marks \sysname's components, and dashed arrows show the
    collective ring, with the failed node's links in red.}
  \label{fig:architecture}
\end{figure}

\textbf{Overview:} \sysname maintains standby nodes as synchronous
replicas of the training nodes, allowing a standby to take over upon
failure without incurring checkpointing overheads during training
or restore and restart overheads during recovery.
To enable this failover, \sysname introduces three components into
each node's training stack, shown shaded in \Cref{fig:architecture}.

During normal training, the nodes in each data-parallel group process their
respective data and collectively reduce the resulting gradients
at each step.
Their SmartNICs intercept the reduced gradients~\mirrorstep{a} and forward
them to the group's standby, which applies the corresponding optimizer
updates~\mirrorstep{b} to remain synchronized with the group
(\Cref{sec:design:standby}).

\sysname detects failures using a heartbeat-based mechanism, where each node
periodically records a heartbeat in the job's existing shared
metadata store, which also tracks membership.
A crash is detected sooner, as the failed node's neighbors observe their broken
connections within milliseconds and announce the failure in the shared
metadata store.

Upon detecting a failure~\recstep{1}, the surviving nodes complete the
interrupted collective using filler data and later use the reversible
optimizer to undo the interrupted step~\recstep{2}
(\Cref{sec:design:consistency}).
Once the surviving nodes and the standby agree on a common step,
\sysname replaces the failed node with the standby~\recstep{3}
using \sysnameshort, its virtualization layer beneath NCCL, which rebinds
the failed node's rank to the standby~(\Cref{sec:design:swap}).
With the training state reconciled and the communication groups
repaired, the job resumes by recomputing the interrupted step.

\subsection{Standby Replica Synchronization}
\label{sec:design:standby}

A standby stays in sync with its data-parallel group by applying the reduced
gradients of each step, rather than requiring
explicit transfers of model and optimizer state.
A naive way to supply these gradients is for a training node to
send them to the standby at each training step.
However, sending them while the step is in progress competes with the collective
for the network bandwidth and slows the step.
Deferring the transfer avoids this competition, but the node must then copy the
gradients to host memory before the next step overwrites them, which stalls
training progress.

\sysname instead adopts a design based on SmartNICs~(SNIC), which are common in GPU clusters~\cite{dgxb200,nvl72}.
The SNIC cheaply mirrors the reduced gradients in hardware as they cross
the network.
It holds them in a buffer and forwards them to the standby between
collectives, when the link is otherwise idle.
This design, however, raises two challenges.
First, the SNIC observes packets rather than gradients, so \sysname must
enable it to identify and reconstruct the reduced gradients.
Second, the SNIC has limited processing and memory resources, so \sysname
must prevent it from losing mirrored gradients or slowing the training
traffic.

\subsubsection{Reconstructing gradients from packets}
\label{sec:design:standby:correct}

NCCL partitions each gradient bucket across several channels
and exchanges both partially and fully reduced chunks during
gradient synchronization.
The NIC splits each chunk into packets.
To reconstruct the reduced gradients, \sysname must identify
the packets carrying fully reduced chunks, reassemble the chunks,
and place each at its offset in the gradient.

\sysname extends NCCL to mark packets carrying fully
reduced chunks with a DSCP value reserved for mirroring.
Since each fully reduced chunk traverses several nodes (\eg{} ring all-reduce), \sysname
marks it on only one hop to avoid redundant mirroring and distributes
the marked chunks evenly across two nodes to balance the replication load.
The SmartNIC then identifies and mirrors the marked packets by matching
the reserved DSCP value in hardware, leaving the original path unchanged.

Each chunk spans multiple packets, so the standby must receive the
mirrored packets of a chunk in order and without duplicates to reassemble
it.
The SmartNIC uses the RDMA packet sequence numbers of each connection to track
packet ordering and also to identify and discard retransmissions.

NCCL transmits the chunks of each bucket across multiple
parallel channels and they may arrive at the standby out of
order with respect to their offsets in the gradient.
However, NCCL sends the chunks within each channel in the same order
at every training step.
A chunk's channel and position within that channel therefore determine
its offset in the gradient.
Since this mapping does not change across training steps, each
training node records it only once, during the initial training steps,
and publishes it in the shared metadata store.
The standby uses this mapping at every training step to place each
received chunk at its corresponding offset.
Once all chunks of a training step have arrived, the standby has
the complete reduced gradients.

\subsubsection{Offloading packet mirroring to the SmartNIC}
\label{sec:design:standby:mirror}

\begin{figure}[t]
  \centering
  \input{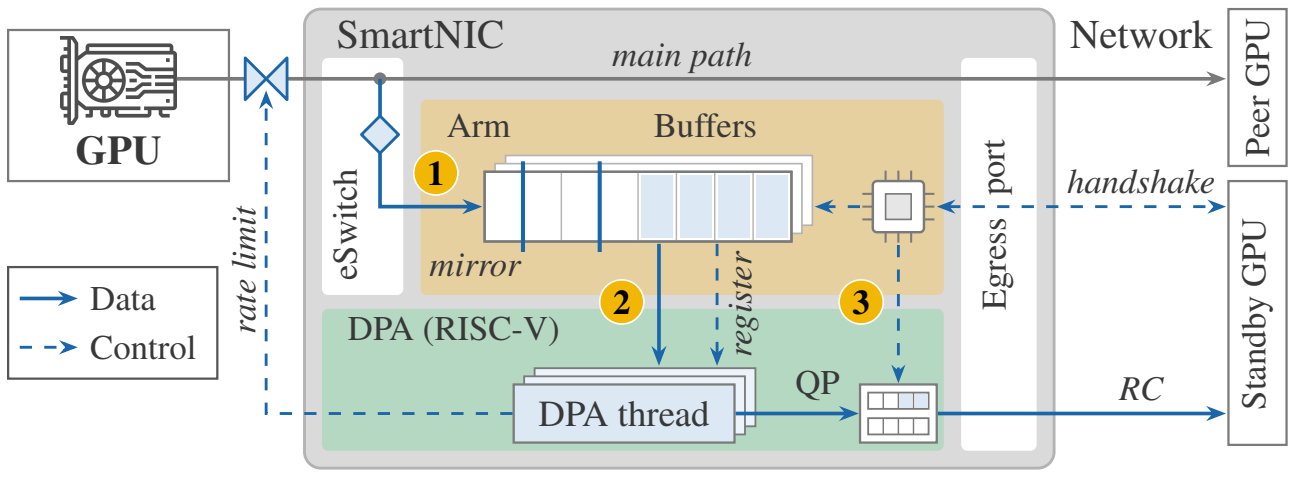}
  \caption{Gradient mirroring on the SmartNIC.
    The eSwitch mirrors reduced gradients packets into the
    buffers~\mirrorstep{1} and forwards the originals on the main path.
    DPA threads forward the buffered packets to the
    standby~\mirrorstep{2}.
    The Arm core sets up the buffers and a reliable connection (RC) to the
    standby~\mirrorstep{3}.
    }
  \label{fig:smartnic}
\end{figure}

\Cref{fig:smartnic} shows how the SmartNIC mirrors gradients to the standby.
\sysname performs packet filtering and mirroring in the SmartNIC's embedded
switch (eSwitch), allowing both to run at line rate~\mirrorstep{1}.
A single data-path accelerator~(DPA) thread cannot forward packets as fast as
the eSwitch mirrors them.
\sysname therefore assigns each mirrored connection a dedicated DPA thread and
connection to the standby.
Since these threads share no state, they forward packets in parallel while
preserving packet order within each connection.

The SmartNIC buffers packets until the DPA forwards them to the
standby~\mirrorstep{2}.
Although the DPA has its own memory, we find that buffering packets there slows
down training traffic through the SmartNIC, consistent with earlier
findings~\cite{benchbf3}.
\sysname instead allocates per-connection buffers in the SNIC's Arm memory
and registers them with the DPA.

\subsubsection{Delivering gradients reliably to the standby}
\label{sec:design:standby:reliable}


Mirrored packets can be lost on the network between the SmartNIC and
the standby.
To tolerate such loss, the Arm cores establish reliable RDMA connections with
the standby before training starts~\mirrorstep{3}.
The RDMA transport handles packet loss and retransmissions, so the
standby receives the chunks of each channel exactly once and in order.

The header of a mirrored packet carries the connection, sequence
number, and buffer of its original destination, so the standby's NIC
would discard the packet if forwarded unchanged.
The DPA therefore sends only the payload of each mirrored packet, as a
write on the reliable connection.
The DPA then redirects each chunk to the next slot of a circular buffer
at the standby.
The last write of a chunk carries the slot index, which notifies the
standby that the chunk is complete.

Once the standby receives the complete reduced gradients of a
step, it acknowledges the step in the shared metadata store and
applies the same optimizer update as the training nodes.
The training nodes wait for this acknowledgment before overwriting
the gradients with those of the next step.
Retaining these gradients also allows the training nodes and the
standby to resume training from a common step upon a failure.

\subsubsection{Avoiding interference with training traffic}
\label{sec:design:standby:interference}

The DPA forwards the buffered packets over the same link that
carries the training traffic.
Forwarding them at full rate during a collective would therefore slow
the collective.
The DPA instead forwards at a limited rate, enforced by a token bucket,
while a collective is in progress.
It infers that the collective has ended once no mirrored packet arrives within a
quiescence interval (5~ms by default), and then drains the buffers at full rate.
\sysnameshort tunes the rate using the standby's acknowledgments
(\Cref{sec:design:standby:reliable}), lowering it when the standby acknowledges
each step with time to spare and raising it otherwise.

However, if the gaps between collectives are too short, the eSwitch fills a buffer
faster than the DPA drains it, and subsequent mirrored packets may be
lost.
To prevent buffer overflow, \sysname employs threshold-based
backpressure.
%
When the occupancy of a buffer exceeds a threshold of half its
capacity, the DPA stops limiting its rate, and the SNIC
signals \sysnameshort to rate-limit the sender until the DPA drains
the buffer below the threshold.
In practice, the DPA drains the buffers without triggering backpressure or
stalling training.

\subsection{Crash Consistency}
\label{sec:design:consistency}

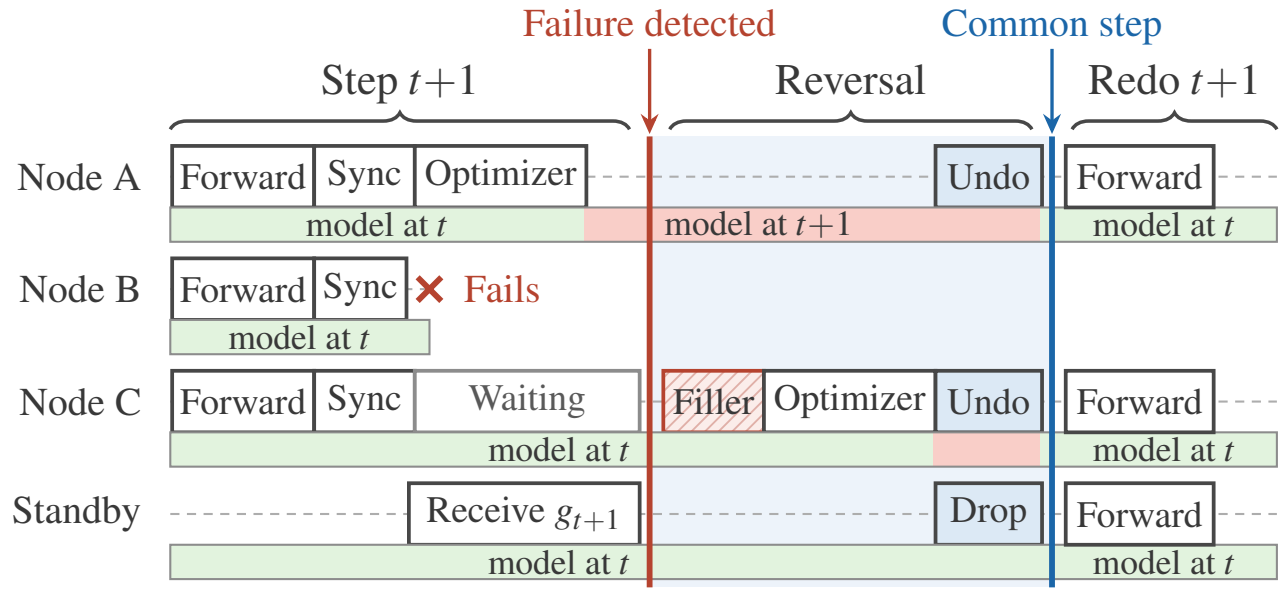
\begin{figure}[t]
  \centering
\begingroup%
\definecolor{archInk}{gray}{0.22}%
\definecolor{sysfill}{HTML}{DCE9F5}%
\definecolor{fail}{HTML}{B5432F}%
\definecolor{failfill}{HTML}{FBEDEA}%
\definecolor{quiettext}{gray}{0.35}%
\definecolor{stOld}{HTML}{E2F3DE}%
\definecolor{stNew}{HTML}{F9CEC8}%
\definecolor{revband}{HTML}{EDF3FA}%
\definecolor{archAccent}{HTML}{1B66A8}%
\noindent\resizebox{\linewidth}{!}{%
\begin{tikzpicture}[
  x=1cm,y=1cm,font=\rmfamily\fontsize{9.5}{11}\selectfont,text=archInk,
  ph/.style={draw=black!72,fill=white,line width=.9pt,minimum height=.52cm,inner sep=0pt,
    font=\rmfamily\fontsize{9}{10.5}\selectfont},
  ours/.style={ph,fill=sysfill},
  bad/.style={ph,draw=fail,fill=failfill,path picture={
    \foreach \i in {-6,...,10}{\draw[draw=fail!42,line width=.45pt]
      ($(path picture bounding box.south west)+(\i*.115,0)$) -- ++(.6,.6);}}},
  idle/.style={ph,draw=black!45,fill=white,text=quiettext},
  lane/.style={anchor=east,font=\rmfamily\fontsize{9.5}{11}\selectfont},
  st/.style={font=\rmfamily\fontsize{8.5}{9.5}\selectfont,text=archInk,inner sep=0pt},
  big/.style={font=\rmfamily\fontsize{10.5}{12}\selectfont,text=archInk},
  hd/.style={big,text height=.26cm,text depth=.07cm,inner sep=0pt},
  ev/.style={font=\rmfamily\fontsize{9.5}{11}\selectfont,text height=.23cm,text depth=.06cm,inner sep=0pt,anchor=south},
  tl/.style={draw=black!32,line width=.5pt,dash pattern=on 2.2pt off 1.8pt},
  evarrow/.style={line width=.8pt,-{Stealth[length=1.7mm,width=1.5mm]}},
  br/.style={decorate,decoration={brace,amplitude=4pt},draw=black!72,line width=.85pt}]
\newcommand{\phase}[5]{\node[#1,minimum width=#3cm-#2cm,anchor=west] at (#2,#4) {#5};}
\newcommand{\stseg}[4]{\fill[#2] (#3,#1-.55) rectangle (#4,#1-.26);}
\newcommand{\stframe}[2]{\draw[draw=black!45,line width=.5pt] (0,#1-.55) rectangle (#2,#1-.26);}
\newcommand{\stlabel}[4]{\node[st,anchor=#3] at (#2,#1-.405) {#4};}
\def\yA{3.07}\def\yB{2.12}\def\yC{1.17}\def\yS{.22}
\fill[revband] (4.05,-.40) rectangle (7.45,3.41);
\foreach \y/\n in {\yA/Node A,\yB/Node B,\yC/Node C,\yS/Standby}{
  \node[lane] at (-.12,\y) {\n};
}
\foreach \y in {\yA,\yC,\yS}{ \draw[tl] (0,\y) -- (9.35,\y); }
\draw[tl] (0,\yB) -- (2.19,\yB);
\phase{ph}{0}{1.2}{\yA}{Forward}
\phase{ph}{1.2}{2.05}{\yA}{Sync}
\phase{ph}{2.05}{3.5}{\yA}{Optimizer}
\phase{ours}{6.45}{7.35}{\yA}{Undo}
\stseg{\yA}{stOld}{0}{3.5}
\stseg{\yA}{stNew}{3.5}{7.35}
\stseg{\yA}{stOld}{7.35}{9.35}
\stframe{\yA}{9.35}
\stlabel{\yA}{1.75}{center}{model at $t$}
\stlabel{\yA}{4.17}{west}{model at $t{+}1$}
\stlabel{\yA}{8.4}{center}{model at $t$}
\phase{ph}{0}{1.2}{\yB}{Forward}
\phase{ph}{1.2}{1.98}{\yB}{Sync}
\draw[draw=fail,line width=1.4pt] (2.09,\yB-.1) -- (2.29,\yB+.1) (2.09,\yB+.1) -- (2.29,\yB-.1);
\node[text=fail,anchor=west,font=\rmfamily\fontsize{9.5}{11}\selectfont] at (2.36,\yB) {Fails};
\stseg{\yB}{stOld}{0}{2.19}
\stframe{\yB}{2.19}
\stlabel{\yB}{1.095}{center}{model at $t$}
\phase{ph}{0}{1.2}{\yC}{Forward}
\phase{ph}{1.2}{2.05}{\yC}{Sync}
\phase{idle}{2.05}{3.95}{\yC}{Waiting}
\phase{bad}{4.15}{5.0}{\yC}{Filler}
\phase{ph}{5.0}{6.45}{\yC}{Optimizer}
\phase{ours}{6.45}{7.35}{\yC}{Undo}
\stseg{\yC}{stOld}{0}{6.45}
\stseg{\yC}{stNew}{6.45}{7.35}
\stseg{\yC}{stOld}{7.35}{9.35}
\stframe{\yC}{9.35}
\stlabel{\yC}{3.9}{east}{model at $t$}
\stlabel{\yC}{8.4}{center}{model at $t$}
\phase{ph}{2.0}{3.95}{\yS}{Receive $g_{t+1}$}
\phase{ours}{6.45}{7.35}{\yS}{Drop}
\stseg{\yS}{stOld}{0}{9.35}
\stframe{\yS}{9.35}
\stlabel{\yS}{3.9}{east}{model at $t$}
\stlabel{\yS}{8.4}{center}{model at $t$}
\draw[draw=fail,line width=1.4pt] (4.05,-.40) -- (4.05,3.41);
\node[ev,text=fail] at (4.05,4.19) {Failure detected};
\draw[evarrow,draw=fail] (4.05,4.15) -- (4.05,3.43);
\draw[draw=archAccent,line width=1.4pt] (7.45,-.40) -- (7.45,3.41);
\node[ev,text=archAccent] at (7.45,4.19) {Common step};
\draw[evarrow,draw=archAccent] (7.45,4.15) -- (7.45,3.43);
\phase{ph}{7.55}{8.8}{\yA}{Forward}
\phase{ph}{7.55}{8.8}{\yC}{Forward}
\phase{ph}{7.55}{8.8}{\yS}{Forward}
\draw[br] (0,3.47) -- node[hd,above=6pt]{Step $t{+}1$} (3.88,3.47);
\draw[br] (4.22,3.47) -- node[hd,above=6pt]{Reversal} (7.28,3.47);
\draw[br] (7.62,3.47) -- node[hd,above=6pt]{Redo $t{+}1$} (9.35,3.47);
\end{tikzpicture}%
}%
\endgroup
  \caption{Reversal of an interrupted training step.\textsuperscript{*}
    Node B fails during the gradient synchronization of step $t+1$:
    Node A has applied the update (red), while Node C is still
    waiting.
    Filler data completes Node C's synchronization, and its queued
    update runs.
    Both nodes then undo the update and the standby drops $g_{t+1}$,
    returning all to the common step $t$.
    The job redoes step $t+1$ with the standby replacing Node~B.}
  \label{fig:reversal}
\end{figure}

Replacing a failed node with the standby is not sufficient to resume
training \emph{correctly}.
Consider the failure in \Cref{fig:reversal}, where Node B fails
during the all-gather phase of the all-reduce in step $t+1$.
By then, some surviving nodes may have received their reduced gradients
and applied the update of step $t+1$ (Node A), while others are still
waiting for gradients from the failed node and remain at step $t$
(Node C).
The standby may also be at step $t$, since it receives the reduced gradients
with a delay.
Resuming training from this state would reduce gradients computed
from different parameters, causing the replicas to diverge.
The surviving nodes and the standby must reach a common step
before training resumes.

One way to limit divergence across nodes is to place barriers between phases of
a training step.
However, these barriers put synchronization on the critical path even
in the absence of failures.
\sysname instead allows the nodes to progress speculatively and,
upon a failure, brings them to a common step by having nodes
that are ahead undo their latest step.

\subsubsection{Reversing the interrupted step}
\label{sec:design:consistency:undo}

A failure leaves the surviving nodes in one of two states with respect
to the interrupted step, having completed it (Node A in
\Cref{fig:reversal}) or still waiting for its gradients (Node C).
%
{\renewcommand{\thefootnote}{*}\footnotetext{The backward pass overlaps with the
gradient synchronization and is omitted from \Cref{fig:reversal} for brevity.}}
\sysname completes the stalled synchronization of a waiting node by
supplying filler data in place of the gradients that the failed node
would have sent.
The node's optimizer update then runs, because the training framework
had already queued it on the GPU behind the synchronization.
Frameworks issue operations to the GPU without waiting for earlier ones
to finish, and a queued operation can no longer be withdrawn.
Every node that applied the update therefore undoes it to return to
the common step $t$, and so does the standby if it had already
received the gradients of step $t+1$ and applied them.

\sysname uses a reversible optimizer that allows a node to recover
its previous state using the reduced gradients, rather than storing
a copy of that state.
We illustrate the undo with Adam~\cite{adam}, which keeps a first
moment $m$ and a second moment $v$ for each parameter $\theta$
(\Cref{tab:undo}).
Given a reduced gradient $g$, an update first advances the moments and
then moves the parameter by a step $u$ computed from the new moments.
The undo starts from $\theta'$, $m'$ and $v'$, which the node holds
after the update.
It recomputes $u(m', v')$ to restore the parameter, and then removes
the gradient from the moments.

The undo thus needs the current state, the reduced gradients of the
step and the hyperparameters of the update, such as the learning rate.
Like the update, it consists only of elementwise operations and
requires neither a forward nor a backward pass, so an undo costs about
as much as an optimizer step.
\sysname provides reversible SGD~\cite{sgd}, Adam~\cite{adam} and
AdamW~\cite{adamW}.

\begin{table}[t]
  \centering
  \small
  \renewcommand{\arraystretch}{1.35}
  \setlength{\tabcolsep}{4pt}
  \setlength{\aboverulesep}{0pt}\setlength{\belowrulesep}{0pt}
  \begin{tabular}{@{}l|l|l@{}}
    \toprule
    \multicolumn{1}{@{}c|}{\textbf{State}} & \multicolumn{1}{c|}{\textbf{Update} $\boldsymbol{\downarrow}$} & \multicolumn{1}{c@{}}{\textbf{Undo} $\boldsymbol{\uparrow}$} \\
    \midrule
    Moment 1 & $m' = \beta_1 m + (1-\beta_1)\,g$ &
      $m = \bigl(m' - (1-\beta_1)\,g\bigr)/\beta_1$ \\
    Moment 2 & $v' = \beta_2 v + (1-\beta_2)\,g^2$ &
      $v = \bigl(v' - (1-\beta_2)\,g^2\bigr)/\beta_2$ \\
    Parameter & $\theta' = \theta - u(m', v')$ &
      $\theta = \theta' + u(m', v')$ \\
    \bottomrule
  \end{tabular}
  \caption{An Adam update and its undo, with moment decay rates
    $\beta_1$ and $\beta_2$.
    The update runs from top to bottom~($\downarrow$) and the undo from
    bottom to top~($\uparrow$).}
  \label{tab:undo}
\end{table}

\subsubsection{Handling floating-point error during undo}
\label{sec:design:consistency:exact}

Floating-point rounding makes an update lossy, so an undo that
reconstructs the old value from the rounded result may miss the
original.
Floating-point values are discrete, and the gap between a value and its
nearest neighbor is one unit in the last place (ULP).
An update rounds its result by up to half a ULP, and the undo carries
this error back, so the reconstructed value often lands on a neighbor
of the original.
An inexact undo would therefore make the nodes diverge, and this
divergence would accumulate over time.

\sysname records a small correction with every update to make the
recovered state exact.
While applying an update, the optimizer also computes the undo of each
new value and compares it with the old value.
Both values are already in GPU registers at that point, so the
comparison adds little to the cost of the update.
Storing the error between the two as a floating-point number would take
as much space as the value itself.
\sysname instead stores how far the recovered value lies from the
original, as a signed count of ULPs.
This distance is zero or one ULP for most values, so \sysname reserves
2 bits each for the parameter and the second moment.
It reserves 4 bits for the first moment, whose error is often larger.
The first moment averages gradients of both signs, which largely
cancel, so it is often much smaller than the gradient added to it, and
the addition then wipes out its low bits.
The three distances of a parameter thus fit in one byte.
The undo later moves its result by the recorded number of ULPs and
lands on the original value.

The distance is occasionally too large for these bits, for instance when a
moment is close to zero.
In such cases, the optimizer saves the old value itself in a separate
list.
It reserves an entry in the list using an atomic counter on the GPU, so
the update proceeds without waiting for the host.
The undo restores these values from the list after correcting the
others.

The corrections occupy one byte per parameter, compared with the 12
bytes occupied by a 32-bit parameter and its two moments.
Each entry of the list adds 12 bytes, 8 for its position and 4 for the
old value.
In total, distance bits and exceptions, amount to less that 5~\% of the training state.

\subsubsection{Bounding divergence across nodes}
\label{sec:design:consistency:bound}

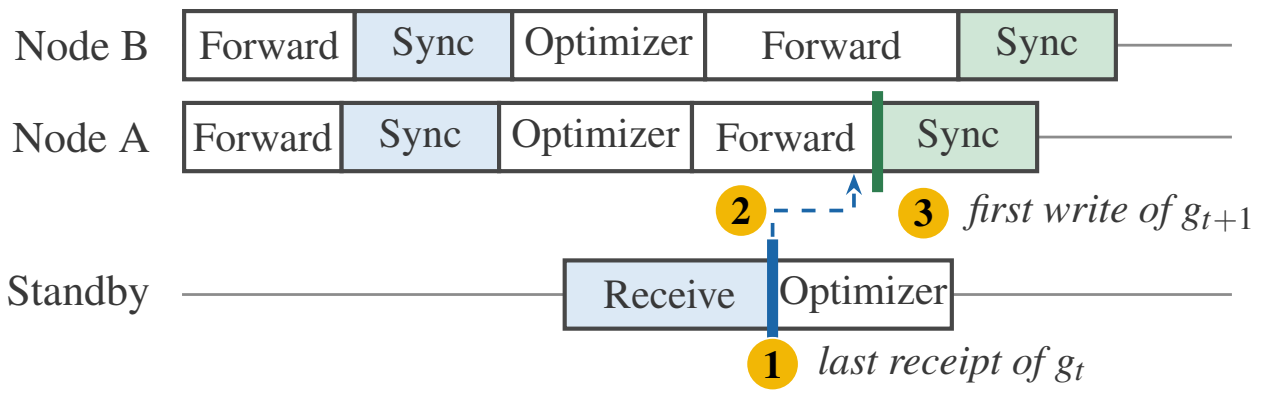
\begin{figure}[t]
  \centering
\begingroup%
\definecolor{archInk}{gray}{0.22}%
\definecolor{sysfill}{HTML}{DCE9F5}%
\definecolor{fail}{HTML}{B5432F}%
\definecolor{quiettext}{gray}{0.35}%
\definecolor{archAccent}{HTML}{1B66A8}%
\definecolor{amber}{HTML}{F2B705}%
\definecolor{nextfill}{HTML}{CFE6D6}%
\definecolor{nextedge}{HTML}{2E7D4F}%
\noindent\resizebox{\linewidth}{!}{%
\begin{tikzpicture}[
  x=1cm,y=1cm,font=\rmfamily\fontsize{9.5}{11}\selectfont,text=archInk,
  ph/.style={draw=black!72,fill=white,line width=.9pt,minimum height=.52cm,inner sep=0pt,
    font=\rmfamily\fontsize{9}{10.5}\selectfont},
  ours/.style={ph,fill=sysfill},
  lane/.style={anchor=east,font=\rmfamily\fontsize{9.5}{11}\selectfont},
  big/.style={font=\rmfamily\fontsize{10.5}{12}\selectfont,text=archInk},
  ack/.style={draw=archAccent,dashed,line width=.8pt,-{Stealth[length=1.6mm]}},
  br/.style={decorate,decoration={brace,amplitude=4pt},draw=black!72,line width=.85pt}]
\newcommand{\phase}[5]{\node[#1,minimum width=#3cm-#2cm,anchor=west] at (#2,#4) {#5};}
\tikzset{num/.style={circle,draw=white,fill=amber,text=black,minimum size=.4cm,inner sep=0pt,
    font=\rmfamily\bfseries\fontsize{8.5}{9}\selectfont},
  data/.style={draw=archAccent,line width=1pt,-{Stealth[length=1.8mm]}},
  lbl/.style={font=\rmfamily\itshape\fontsize{9}{10.5}\selectfont,text=archInk},
  wr/.style={ph,fill=sysfill},wn/.style={ph,fill=nextfill}}
\foreach \y/\n in {1.9/Node B,1.2/Node A,0/Standby}{
  \node[lane] at (-.12,\y) {\n};
  \draw[draw=black!45,line width=.6pt] (0,\y) -- (8.0,\y);
}
\phase{ph}{0}{1.3}{1.9}{Forward}
\phase{wr}{1.3}{2.5}{1.9}{Sync}
\phase{ph}{2.5}{3.97}{1.9}{Optimizer}
\phase{ph}{3.97}{5.9}{1.9}{Forward}
\phase{wn}{5.9}{7.1}{1.9}{Sync}
\phase{ph}{0}{1.2}{1.2}{Forward}
\phase{wr}{1.2}{2.4}{1.2}{Sync}
\phase{ph}{2.4}{3.87}{1.2}{Optimizer}
\phase{ph}{3.87}{5.3}{1.2}{Forward}
\phase{wn}{5.3}{6.5}{1.2}{Sync}
\phase{wr}{2.9}{4.5}{0}{Receive}
\phase{ph}{4.5}{5.85}{0}{Optimizer}
\draw[draw=archAccent,line width=2.4pt] (4.5,-.34) -- (4.5,.42);
\node[num] at (4.5,-.53) {1};
\node[lbl,anchor=west] at (4.72,-.53) {last receipt of $g_t$};
\draw[ack] (4.5,.44) -- (4.5,.64) -- (5.12,.64) -- (5.12,.92);
\node[num] at (4.26,.64) {2};
\draw[draw=nextedge,line width=2.4pt] (5.3,.78) -- (5.3,1.55);
\node[num] at (5.65,.62) {3};
\node[lbl,anchor=west] at (5.87,.62) {first write of $g_{t+1}$};
\end{tikzpicture}%
}%
\endgroup
  \caption{The barrier between consecutive steps.
    The standby is typically the last to receive the gradients
    $g_t$~\mirrorstep{1} and acknowledges them~\mirrorstep{2}.
    Node A, the first to write $g_{t+1}$, waits for this acknowledgment before its next synchronization~\mirrorstep{3}.}
  \label{fig:barrier}
\end{figure}

Undoing an update requires the gradients of that step, but the
backward pass of the next step overwrites them.
\sysname therefore maintains an invariant on when gradients may be
overwritten.
A node overwrites the gradients of a step only after the standby and
every training node have received all the reduced gradients of that
step.

This invariant makes the common step simple to determine.
The last step that satisfies it is a step that every node and the
standby can reach without further gradient communication.
A node is at most one step ahead of it, and the gradients needed to
undo that step are still in place.
This holds whether the nodes form a single data-parallel group or
several, as with pipeline parallelism, where nodes in different stages
share no gradient synchronization.

\sysname enforces the invariant by having every node and the standby
acknowledge each step in the shared metadata store once they hold its reduced
gradients.
A training node does so when its gradient synchronization completes,
and the standby when it has received all of them.
A node then waits at a single barrier before the backward pass of the
next step until all acknowledgments of the previous step arrive
(\Cref{fig:barrier}).
Normally, they arrive during the forward pass of the next
step, allowing training to proceed without stalling.

Upon a failure, the common step is the last step acknowledged by all
nodes and the standby, which excludes the interrupted step since the
failed node never acknowledged it.
Every node that has applied a later update undoes it, and the standby
does the same.
A standby that is behind instead applies the steps that it has yet to
apply up to the common step, and discards any gradients of the
interrupted step.
A failure therefore discards at most one training step and the forward
pass of the following step.

\subsection{Standby Hot-Swapping}
\label{sec:design:swap}

In addition to restoring a common step across nodes, \sysname must integrate the
standby into the training group.
It does so online, without restarting the surviving nodes or re-initializing
their training and network state.
For replica maintenance, the standby runs only the optimizer and stays out of
the training group's forward and backward passes and its collectives.

Integrating the standby into the training group is challenging because
collective communication libraries such as NCCL~\cite{nccl} fix the membership
of a group at initialization.
At initialization, NCCL builds a \emph{communicator} on each member,
which records the member's \emph{rank} in the group, the group's
topology, and its connections to its neighbors.
Replacing even a single node requires every node to re-create its
communicator, tearing down healthy connections and repeating the costly
communicator initialization across the entire job.

\begin{figure}[t]
  \centering
\begingroup%
\definecolor{archInk}{gray}{0.22}%
\definecolor{sysfill}{HTML}{DCE9F5}%
\definecolor{fail}{HTML}{B5432F}%
\definecolor{failfill}{HTML}{FBEDEA}%
\definecolor{quiet}{gray}{0.62}%
\definecolor{quiettext}{gray}{0.35}%
\definecolor{archAccent}{HTML}{1B66A8}%
\noindent\resizebox{\linewidth}{!}{%
\begin{tikzpicture}[
  x=1cm,y=1cm,font=\rmfamily\fontsize{9.5}{11}\selectfont,text=archInk,
  nd/.style={circle,draw=black!72,fill=white,line width=.9pt,minimum size=.58cm,inner sep=0pt},
  ours/.style={nd,fill=sysfill},
  bad/.style={nd,draw=fail,fill=failfill,text=fail},
  gone/.style={nd,draw=quiet,densely dashed,text=quiet},
  link/.style={draw=black!72,line width=.9pt,-{Stealth[length=1.7mm]}},
  new/.style={draw=archAccent,line width=1.4pt,-{Stealth[length=1.9mm]}},
  lost/.style={draw=fail,densely dashed,line width=.9pt,-{Stealth[length=1.7mm]}},
  idle/.style={draw=quiet,densely dashed,line width=.9pt},
  lbl/.style={font=\rmfamily\itshape\fontsize{9}{10.5}\selectfont,text=quiettext},
  big/.style={font=\rmfamily\fontsize{10.5}{12}\selectfont,text=archInk}]
\def\R{1.15}\def\Ry{.95}
\newcommand{\hop}[2]{\draw[#1] (#2-19:\R\space and \Ry) arc[start angle=#2-19,end angle=#2-71,x radius=\R,y radius=\Ry];}
\node[nd] at (180:\R) {A};
\node[nd] at (0,\Ry) {B};
\node[nd] at (0:\R) {C};
\node[nd] at (0,-\Ry) {D};
\hop{link}{180}\hop{link}{90}\hop{link}{0}\hop{link}{270}
\node[ours] at (0,0) {S};
\draw[idle] (-.6,0) -- (-.31,0) (.31,0) -- (.6,0);
\foreach \x in {-.6,.6}{ \fill[white,draw=quiet,line width=.8pt] (\x,0) circle (.055); }
\node[lbl] at (0,-.5) {standby};
\node[lbl,text=archAccent,anchor=west] at (.32,1.08) {rank 1};
\node[big] at (0,-1.56) {(a) Before failure};
\begin{scope}[xshift=3.75cm]
\node[nd] at (180:\R) {A};
\node[bad] at (0,\Ry) {B};
\draw[draw=fail,line width=1.4pt] (.3,1.05) -- (.5,1.25) (.3,1.25) -- (.5,1.05);
\node[nd] at (0:\R) {C};
\node[nd] at (0,-\Ry) {D};
\hop{lost}{180}\hop{lost}{90}\hop{link}{0}\hop{link}{270}
\node[ours] at (0,0) {S};
\draw[idle] (-.6,0) -- (-.31,0) (.31,0) -- (.6,0);
\foreach \x in {-.6,.6}{ \fill[white,draw=quiet,line width=.8pt] (\x,0) circle (.055); }
\node[lbl,text=fail] at (-1.12,.96) {filler};
\node[lbl,text=fail] at (1.12,.96) {filler};
\node[big] at (0,-1.56) {(b) Upon failure};
\end{scope}
\begin{scope}[xshift=7.5cm]
\node[nd] at (180:\R) {A};
\node[gone] at (0,\Ry) {B};
\node[nd] at (0:\R) {C};
\node[nd] at (0,-\Ry) {D};
\hop{link}{0}\hop{link}{270}
\node[ours] at (0,0) {S};
\draw[new] (-.84,0) -- (-.33,0);
\draw[new] (.31,0) -- (.82,0);
\node[lbl,text=archAccent] at (0,.475) {rank 1};
\node[big] at (0,-1.56) {(c) After swap};
\end{scope}
\end{tikzpicture}%
}%
\endgroup
  {\phantomsubcaption\label{fig:hotswap:before}}%
  {\phantomsubcaption\label{fig:hotswap:failure}}%
  {\phantomsubcaption\label{fig:hotswap:after}}%
  \caption{Hot-swapping a node in a collective ring.
    (a)~The standby (S) holds a prepared communicator with
    unattached links.
    (b)~Node B's neighbors complete the interrupted collective with
    filler data.
    (c)~They connect to the standby, which takes over Node B's rank;
    Node D's links never change.}
  \label{fig:hotswap}
\end{figure}
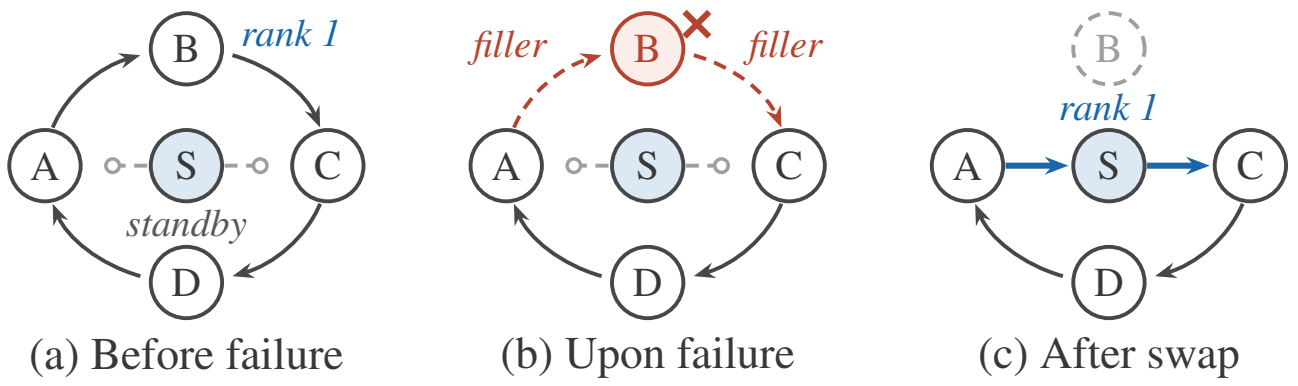

\sysname instead virtualizes group membership.
\sysnameshort sits between NCCL and the network and decides which node
holds each rank.
Upon a failure, it rebinds the failed node's rank to the standby and
publishes the new mapping in the shared metadata store.
Only the failed node's neighbors reconnect (\Cref{fig:hotswap:before}).
NCCL on the surviving nodes keeps addressing the same ranks, unaware
of change in the underlying nodes.

Swapping a node inside a live group raises three challenges.
First, to take over a rank, the standby must hold the communicator
of the node it replaces, but NCCL builds a communicator only through an
exchange among all members of the group
(\Cref{sec:design:swap:prepare}).
Second, the failure interrupts a collective, which NCCL can neither
complete nor cancel, leaving the surviving nodes blocked in it
(\Cref{sec:design:swap:complete}).
Third, the standby's connections must continue exactly where those of
the failed node stopped, although it can no longer report
where that was (\Cref{sec:design:swap:rebind}).

\subsubsection{Preparing the standby's communicator}
\label{sec:design:swap:prepare}

To create a group, each node exchanges its address and hardware
description with the others and computes the group's topology and its
own connections based on the received information.
This computation is deterministic: a node that receives the same
messages builds the same communicator.
\sysname uses this property to build the standby's communicator
without involving the group.

Each training node records the messages it exchanges while its group
is created and publishes this record in the shared metadata store.
The standby then runs NCCL's regular initialization, but
\sysnameshort serves each message from a node's record instead of the
network.
The standby thus obtains the communicator of that node, with the same
rank, the same ring, and the same neighbors.
\sysnameshort verifies that the replay consumes the entire record and
reproduces the recorded ring, so a mismatch surfaces during
preparation and not during recovery.
The standby repeats this once, in the background, for every node of its
group and therefore holds a communicator for whichever node fails.
This one-time step is not in the critical path and adds no GPU memory
overhead on the standby.

A prepared communicator lacks only its connections.
The neighbors of its rank are still connected to the training node
that holds the rank, so \sysnameshort leaves the standby's end of each
link unattached (\Cref{fig:hotswap:before}).
Everything else is in place, including NCCL's buffers and GPU kernels.
Since no training node takes part in the preparation, a standby can be
prepared at any time, including while its group is training.

\subsubsection{Completing the interrupted collective}
\label{sec:design:swap:complete}

A failure leaves the surviving nodes with a collective that cannot
complete: the one in flight when the node failed, or the next one
they issue.
In a ring, every node's result depends on data that travels through
the failed node, so the collective stalls on all surviving nodes.
NCCL cannot resolve this stall.
It treats a broken connection as fatal, and aborting the collective
destroys the communicator that the swap must preserve.

\sysnameshort instead hides the failure from NCCL.
It withholds the connection error, so that NCCL keeps waiting as it
would for a slow peer.
Once every surviving node and the standby have learned of the failure,
\sysnameshort on each neighbor completes the transfers on its link to
the failed node locally (\Cref{fig:hotswap:failure}).
It discards the data that the neighbor sends on this link and supplies
filler data in place of the data that the neighbor expects to receive.
The collective thus runs to completion on every surviving node through
NCCL's regular code path, which leaves NCCL's internal state as
consistent as after any other collective.
Its result is meaningless, and the nodes later undo the update
computed from it.

The swap further requires every link to be idle, with the same
collectives completed at both of its ends.
A training step issues a sequence of collectives, and the failure may
find some nodes further along in it than others.
A collective that one node has issued completes only when all nodes
issue it, so the nodes cannot fall back to an earlier point.
They instead report their positions in the shared metadata store and adopt the
furthest one as their common boundary.
The first node to compute the boundary stores it with an atomic
compare-and-set and all others follow it, so the nodes agree without a
coordinator.
A node that is behind issues the remaining collectives on scratch
buffers and discards their results.
All surviving nodes then stand at the same collective boundary, with
no collective in flight.

\subsubsection{Rebinding the failed rank to the standby}
\label{sec:design:swap:rebind}

At the common boundary, \sysnameshort rebinds the failed node's rank
to the standby (\Cref{fig:hotswap:after}).
The standby selects the communicator that it prepared for this rank,
and each neighbor of the failed node replaces its broken connection
with a new one to the standby.
We describe the swap for a ring, and it applies equally to a tree,
where the neighbors are parent and children.

New connections alone are not sufficient, because NCCL keeps state at both ends
of every link.
Each end counts the chunks it has sent and received, and NCCL uses these counts
to locate the next chunk in the link's buffers.
The neighbors' counts reflect every collective since training began,
whereas the standby's prepared communicator starts at zero and the
failed node's counts are lost.
\sysname recovers them from the surviving ends.
At a collective boundary, no chunk is in transit, so both ends of a
link have counted the same number of chunks.
Each neighbor therefore passes its counts to the standby, which adopts
them for its own end of the link.
The standby's communicator then continues exactly where the failed
node's stopped, without any input from the failed node.

While the swap is in progress, \sysnameshort holds any collective that the
training framework issues on a neighbor, so the framework observes a
slower collective and not an error.
The swap itself runs on a separate thread beneath NCCL, outside the
training loop.
All other nodes keep their connections and do not pause. A collective
that they issue early waits for data until the ring is whole again.

With the ring whole, the group re-executes the interrupted step with
the standby in the failed node's rank.
From then on, the standby is an ordinary training node, and the
SmartNICs stop mirroring gradients to it.

With pipeline parallelism, a node belongs to more than one
communicator, one for its data-parallel group and one for the stages
of its pipeline.
The swap works the same way for each of them. The standby prepares
every communicator of a node, and \sysnameshort rebinds the failed
node's rank in all of them.

\section{Implementation}
\label{sec:impl}

We implement a prototype of \sysname in about 16K~lines of code across four
layers of the training stack.
%
At the training framework layer, we extend PyTorch~2.15 with reversible
optimizers (530~lines of CUDA kernels) and a resumable dataloader that saves and
restores its position.
Together, they allow a training process to undo a step and repeat it
on the same data.
Each process runs the recovery logic in a separate thread outside the
training loop.
This thread also uses PyTorch's key-value store for acknowledgments and
heartbeats.

At the collective communication layer, we patch NCCL~2.30 to mark
fully reduced chunks of an all-reduce, record the messages exchanged
during communicator initialization, and hold new collectives during
recovery.
%
%
We record the initialization messages in NCCL's bootstrap layer,
which replays them on the standby without modifying the remaining initialization
process.
To hold new collectives during recovery, we add a check at the
start of each collective call that blocks the caller until recovery
completes.
This check also counts the collectives to determine the collective
boundary~(\Cref{sec:design:swap:complete}).

Below NCCL, \sysnameshort runs as a network plugin that controls all inter-node
connections transparently to NCCL.
The plugin implements an RDMA transport over RoCE in about 8K~lines of
C++.
Since a queue pair's traffic class is fixed when it connects,
the plugin sends marked chunks over separate queue pairs configured
with the reserved DSCP value.
It detects a failure when a node's control socket closes
or an RDMA operation returns an error.
After a failure, the stale contents of the receive buffers serve as the filler
data, since the plugin completes operations without transferring data.

Finally, gradient mirroring runs on the BlueField-3 (BF3) SmartNIC.
The mirroring pipeline is 4K~lines of C and C++ on DOCA~3.3, a third of which
runs on the DPA.
The BF3's Arm cores and DPA attach to the eSwitch through scalable functions
(SFs), lightweight NICs that the BF3 creates for its own use.
Mirrored packets arrive on a capture SF with RDMA disabled, so that they are
received as raw frames, and leave from a mirror SF that holds the reliable
connections to the standby.
A single DPA thread forwards 10~Gb/s, so \sysnameshort uses multiple queue
pairs, each with its own DPA thread and a ring of 16{,}384 packets.
A thread sends each payload directly from the ring without copying it to a
separate send buffer.

\section{Evaluation}
\label{sec:eval}


\subsection{Experimental Setup}
\label{sec:eval:setup}

\paragraph{Testbed.}
Our testbed has five nodes, each with one NVIDIA A100 GPU (80~GB), a
28-core Intel Xeon Gold~5420+ CPU, and 256~GB of memory.
Four nodes train, and the fifth acts as the replacement node.
The nodes train over a 100~Gb/s RoCE network.
The two training nodes that mirror gradients connect to it through NVIDIA
BlueField-3 SmartNICs, each with 8~Arm cores and 16~GB of
memory, and the other nodes through ConnectX-6 NICs.
For scaling experiments, we use AWS g5 instances with NVIDIA A10G GPU (\Cref{sec:eval:scale}).

\begin{table}[t]
  \centering
  \footnotesize
  \renewcommand{\arraystretch}{1.15}
  \setlength{\tabcolsep}{3.4pt}
  \setlength{\aboverulesep}{0pt}\setlength{\belowrulesep}{0pt}
  \begin{tabular}{@{}l|l|l|r@{}}
    \toprule
    \multicolumn{1}{@{}c|}{\textbf{System}} & \multicolumn{1}{c|}{\textbf{Class}} &
      \multicolumn{1}{c|}{\textbf{Checkpoints}} & \multicolumn{1}{c@{}}{\textbf{Iteration (s)}} \\
    \midrule
    TorchElastic~\cite{torchelastic} & Cold restart & Remote, asynchronous & 0.95 \\
    CheckFreq~\cite{checkfreq} & Cold restart & Remote, asynchronous & 0.99 \\
    Megatron-LM~\cite{megatron-sc21} & Cold restart & Remote, synchronous & 1.08 \\
    Gemini~\cite{gemini} & Warm restart & Peer memory & 1.76 \\
    TrainMover~\cite{trainmover} & Warm resume & Remote, synchronous & 1.08 \\
    TorchFT~\cite{torchft} & Hot restart & None & 0.93 \\
    \midrule
    \sysname & Hot resume & None & 0.96 \\
    \bottomrule
  \end{tabular}
  \caption{Evaluated systems, with the time of one iteration
    \emph{without} fault tolerance enabled.}
  \label{tab:baselines}
\end{table}

\paragraph{Baselines.}
\Cref{tab:baselines} summarizes the systems we evaluate.

\emph{Checkpoint-optimized systems.}
TorchElastic and Megatron-LM checkpoint to remote storage at a fixed
interval, and restart every process from the latest checkpoint after a failure.
CheckFreq writes each checkpoint while training continues and
tunes the interval to bound its overhead, while Gemini checkpoints every
iteration to the CPU memory of peer nodes.
In our experiments, remote checkpoints use a separate 100~Gb/s network to not interfere with training traffic.

\emph{Recovery-optimized systems.}
TrainMover replaces the failed node with a standby whose processes are
already initialized and require fewer reconnection steps, but every node
then restores a checkpoint.
TorchFT's replicas agree on every step through a coordinator.
After a failure, the survivors keep training with fewer ranks until a new rank joins.
During this period, each step reduces gradients from fewer ranks, so the run is not bit-exact with a failure-free one.

\paragraph{Workload.}
Unless stated otherwise, we train Llama~3.2~1B with data parallelism (DP=4) as the workload for experiments.
Separately we also evaluate other models and parallelism strategies.
All systems train with the AdamW optimizer~\cite{adamW}.


\subsection{End-to-End Training Speed}
\label{sec:eval:speed}

\begin{figure}[t]
  \centering
  \includegraphics[width=\columnwidth]{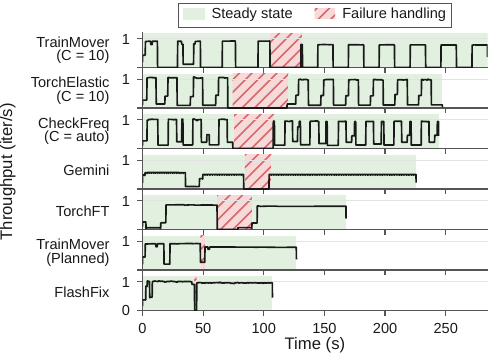}
  \caption{Training throughput through a node failure in iteration~40.
    $C$ is the number of iterations per checkpoint.}
  \label{fig:throughput}
\end{figure}

\begin{figure*}[t!]
  \centering
  \includegraphics[width=\textwidth]{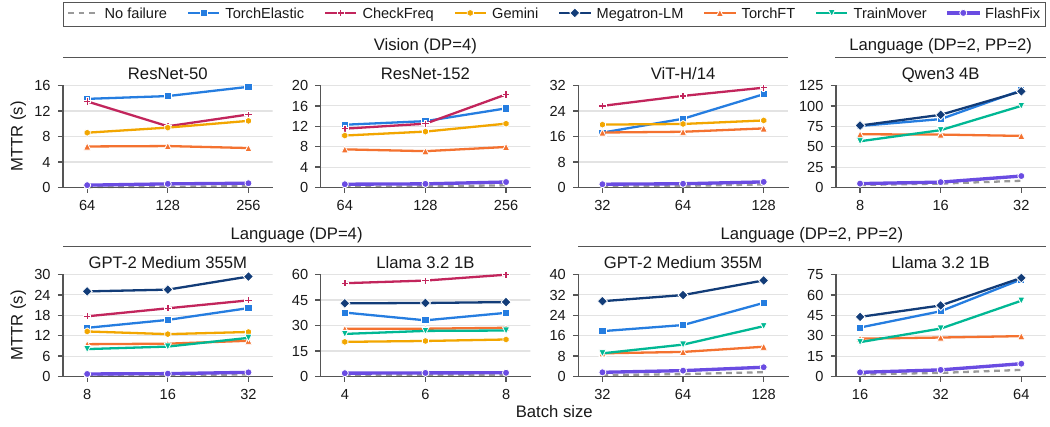}
  \caption{Mean time to recover (MTTR) from a node failure.\textsuperscript{*}
    \emph{No failure} is the time of the same iteration without a failure.
    The batch size is in images for the vision models and in token sequences
    for the language models.}
  \label{fig:mttr}
\end{figure*}

We first measure how fast a job trains when one of its nodes fails.
We train for 100~iterations and kill one node's training process partway
through iteration~40.
TorchElastic and TrainMover checkpoint every 10~iterations, CheckFreq at
the interval its optimizer auto-tunes (10 here), and Gemini every iteration.
We also run TrainMover's \emph{planned} migration, in which no node fails and the
leaving node hands its state to the standby; this serves as a comparison point for a system that has optimized its recovery step for planned transitions.

\Cref{fig:throughput} shows each job's throughput over time.
The other systems lose throughput both before the failure and at it.
TorchElastic, CheckFreq, and TrainMover stop training at every checkpoint,
while TorchFT and Gemini coordinate or copy state in every iteration, which
lowers their throughput by 21\% and 11\%.
At the failure, each of them restarts processes, restores the training
state, or both, and makes no progress for 22--46~s.
\sysname never stops training, and its standby already holds the failed
node's state, so its throughput dips for only 2.1~s, mostly just to
recompute the failed iteration.
As a result, \sysname handles the failure 10--21$\times$ faster and
completes the job 1.6--2.7$\times$ faster (107~s against 168--285~s).
It is even 1.2$\times$ faster than TrainMover's planned migration, which
has no failure to recover from.

\subsection{Recovery Time}
\label{sec:eval:mttr}

\begin{figure*}[t]
  \centering
  \begin{subfigure}[b]{2.18in}
    \centering
    \includegraphics{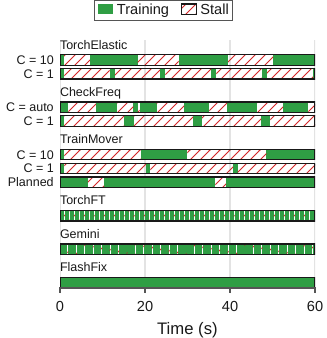}
    \caption{Steady-state iterations}
    \label{fig:cost:stalls}
  \end{subfigure}\hfill
  \begin{subfigure}[b]{2.64in}
    \centering
    \includegraphics{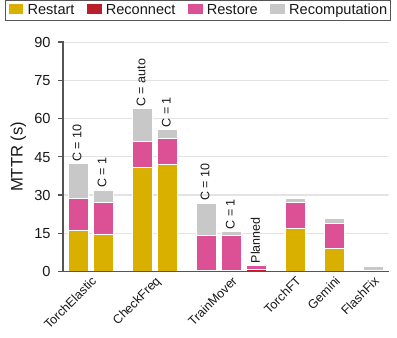}
    \caption{Recovery overhead breakdown}
    \label{fig:cost:mttr}
  \end{subfigure}\hfill
  \begin{subfigure}[b]{2.14in}
    \centering
    \includegraphics{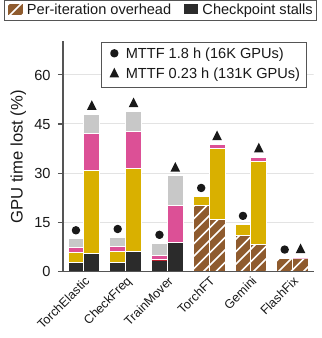}
    \caption{GPU time lost at scale}
    \label{fig:cost:lost}
  \end{subfigure}
  \caption{The cost of fault tolerance.
    $C$ is the number of iterations per checkpoint; CheckFreq auto-tunes
    it to 10.
    The mean times to failure (MTTF) are those projected for jobs of 16K and
    131K~GPUs~\cite{kokolis}.
    Colors in (b) and (c) match.}
  \label{fig:cost}
\end{figure*}

Failure handling is where \sysname differs most from the other systems.
We measure it across workloads as the mean time to recovery (MTTR),
the time from the failure until the job has completed the iteration that
the failure interrupted.
We train three vision models (ResNet-50, ResNet-152, and ViT-H/14) and
three language models (GPT-2~Medium, Llama~3.2~1B, and Qwen3~4B), each at
different batch sizes.
The models train with data- and pipeline-parallelism across the four training nodes
(DP=4) as shown.
We kill one node's training process partway
through an iteration (the same one in every run, for a fair comparison).
The systems that checkpoint do so every 10~iterations, and the failure
hits the last iteration before a checkpoint, so they repeat the
iterations before it.

\Cref{fig:mttr} shows the MTTR for each run.
{\renewcommand{\thefootnote}{*}\footnotetext{Some systems are incompatible under certain configurations.}}
The systems that checkpoint need to restore the training state on every node and
then repeat nine iterations, so their MTTR grows with both the model and
the batch size, from 57--76~s at the smallest batch to
100--119~s at the largest for Qwen3~4B.
Gemini and TorchFT repeat only the interrupted iteration, but still
transfer state.
Gemini restarts every process and restores the state from peer memory
(8--14~s and up to 10~s), and TorchFT waits for a collective to time out
before a new process copies the state from a survivor, so its MTTR grows
with the model, from 6--8~s for the ResNets to 63--65~s for Qwen3~4B.
\sysname neither restarts processes nor moves state. The surviving nodes
undo the interrupted iteration, the
standby takes the failed node's place, and the
job repeats that one iteration.
Its MTTR is the lowest at every point, 0.4--14.1~s against
6.2--119~s, which is 3.2--38.0$\times$ faster than the other systems.

\subsection{Cost of Fault Tolerance}
\label{sec:eval:cost}

\begin{figure}[t]
  \centering
  \includegraphics{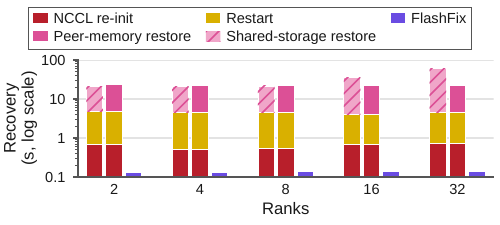}
  \caption{Time in each recovery stage of existing systems as the job grows.
    \sysname eliminates nearly all of it.}
  \label{fig:scale}
\end{figure}

We now separate what each system pays for supporting fault
tolerance while nothing fails and when recovering from a failure, and how it impacts overall GPU efficiency.

\Cref{fig:cost:stalls} shows a minute of each job without a
failure.
The systems that checkpoint trade stalls for lost work.
A checkpoint every 10~iterations stops training for 52--63\% of the time,
and a checkpoint every iteration, which leaves the least work to redo,
for 92--95\%.
TorchFT and Gemini never stop training, but every iteration takes longer, which the figure draws as a stall.
\sysname never stops training, and its mirroring and reversible optimizer
add 4\% to an iteration.

\Cref{fig:cost:mttr} splits the MTTR into
restarting or reconnecting the job's processes, restoring the training
state, and recomputing the lost work.
Checkpointing more often shrinks only the last part. For TorchElastic, a
checkpoint every iteration cuts the recomputation from 13.5~s to 4.8~s, but
restart and restore still take 27~s.
The systems that avoid one part still pay for another.
TrainMover keeps its processes and reconnects in 0.5~s, but restores in
13.8~s; TorchFT waits 17.0~s to detect the failure and copies the state in
10.3~s; and Gemini restarts in 8.9~s and restores from peer memory in
9.8~s, not counting detection.
Every other system therefore spends at least 14~s per failure before it
trains again, while \sysname reconnects the standby in 0.5~s and has no
state to restore, so 1.7~s of its 2.2~s goes to repeating the interrupted
iteration, which no system avoids.

\Cref{fig:cost:lost} combines the two costs to simulate the goodput
of jobs of 16K and 131K~GPUs, with the failure rates and the restart and
checkpoint-loading times of large production
jobs~\cite{kokolis,trainmover} and each system's best checkpoint interval.
With a failure every 1.8~hours, the systems that checkpoint lose 9--10\% of
the GPU time, and TorchFT and Gemini lose 23\% and 14\%, most of it to
their per-iteration overhead.
With a failure every 0.23~hours, recovery dominates: the other systems lose
29--49\%, and restarts alone cost those that restart 22--25\%.
\sysname loses 4.1\% and 4.4\%, nearly all of it to the 4\% that it adds to
every iteration, so its cost barely grows with the failure rate, and it
loses 2.1--11.2$\times$ less GPU time than the other systems.
With higher bandwidth networks already common in datacenters, this cost
will be even lower.

\subsection{Recovery at Scale}
\label{sec:eval:scale}

\begin{figure*}[t]
  \centering
  \begin{minipage}[t]{2.45in}
    \centering
    \includegraphics{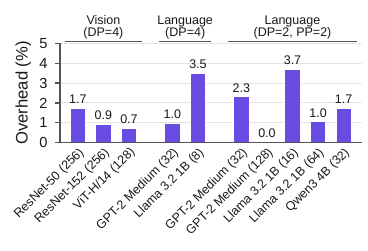}
    \captionof{figure}{\sysname's per-iteration overhead compared to a run without fault tolerance enabled. Parentheses contain the batch size.}
    \label{fig:overhead}
  \end{minipage}\hfill
  \begin{minipage}[t]{2.25in}
    \centering
    \includegraphics{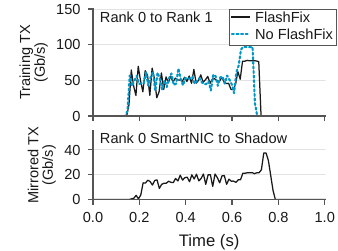}
    \captionof{figure}{Traffic that a node sends over one iteration
      (top) and that its SmartNIC mirrors (bottom).}
    \label{fig:mirror}
  \end{minipage}\hfill
  \begin{minipage}[t]{2.00in}
    \centering
    \includegraphics{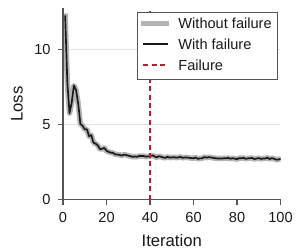}
    \captionof{figure}{Training loss with and without a failure at
      iteration~40. The two match bit for bit.}
    \label{fig:correctness}
  \end{minipage}
\end{figure*}

We now examine the recovery steps that existing systems have in common,
and how each scales, on a 32-node cluster.
After a failure, these systems restart the job's processes, re-initialize
NCCL, and restore the training state from shared storage or from peer
memory.
We measure each step for jobs of 2 to 32~ranks, one per node, that lose
one rank and restore the training state of Llama~3.2~1B.
We measure only the recovery itself, not the iteration that a job repeats
after it.

\Cref{fig:scale} shows the recovery time at each size.
\sysname recovers in 0.13--0.14~s at every size, because only the failed
rank's neighbors reconnect to the standby.
Given the mirrored traffic that the standby receives during training, it is
already in a consistent state and ready to resume immediately.
Systems that restart, on the other hand, involve every rank.
Restarting the processes and creating a new communicator take 4.0--4.8~s (\emph{Restart} and
\emph{NCCL re-init}), and every rank then restores its state.
The restore takes the longest, and how it scales depends on its source.
From shared storage, it takes 16--56~s as the job grows from 2 to
32~ranks, bottlenecked by the network and the storage nodes, which must
serve many ranks at once.
From peer memory, it takes 18~s at every size.
In total, a job that restarts recovers in 21--61~s, whereas \sysname
removes every one of these bottlenecks for near-instant recovery.

\subsection{Overhead on Failure-Free Training}
\label{sec:eval:mirror}

While nothing fails, \sysname's cost is mirroring the reduced gradients to
the standby and running the reversible optimizer, which records a
correction with every update.
We measure both together, as the increase in iteration time over the same
job without \sysname, which trains with PyTorch's AdamW.

\Cref{fig:overhead} shows the overhead for each workload at its largest
batch size, including with pipeline parallelism.
Large batches are essential for efficient training, and they favor
\sysname.
A longer forward pass gives it time to finish mirroring the
previous iteration's gradients.
The overhead is at most 3.7\%, and generally below 2\%.
The reversible optimizer is a small part of it. On its own, without
mirroring, it adds less than 0.5\% to an iteration across the six models, and
its share shrinks as the batch grows, as its cost depends only on the
model's size.

The rest of the overhead comes from sharing the egress link.
SmartNIC forwards the mirrored gradients over the same 100~Gb/s link that carries its node's
training traffic.
\Cref{fig:mirror} shows both over one iteration.
For most of the backward pass, the node sends at about 50~Gb/s with and
without \sysname, and its SmartNIC mirrors in the link's spare capacity at
no cost.
Only at the end of the backward pass, where the node alone fills the link,
do the mirrored gradients take 21~Gb/s from it, so the node sends for
longer and the iteration takes 3\% longer.
Mirroring therefore slows training only while the link is full, which is
an artifact of our testbed's 100~Gb/s network.
Training clusters already have high bandwidth networks, commonly between 400--800~Gb/s~\cite{bf3,bf4}; on such links, the mirrored gradients would fit in the
spare capacity, making the overhead negligible even for large models.
They typically have one NIC per GPU, so what a SmartNIC mirrors is
bounded by the gradients that fit in one GPU's memory~\cite{nvl72}.

\subsection{Correctness}
\label{sec:eval:correctness}

Finally, we check that a job that recovers with \sysname trains as if
nothing had failed.
We train for 100~iterations twice (on the same data), once without a
failure, and once killing a node's training process during iteration~40.

\Cref{fig:correctness} shows the loss at every iteration of both
runs.
The loss that each node reports is identical in every bit in the two runs,
at all 100~iterations.
From iteration~40 on, the standby reports the same losses as the node that
it replaces does in the run without a failure.
The recovery therefore leaves no trace in the training. The surviving nodes
undo the interrupted iteration exactly, the standby holds the failed node's
state from the mirrored gradients, and the job
repeats the iteration on the same data.
The correction data adds at most 4\% to the GPU memory footprint
of the training state.

\section{Related Work}
\label{sec:rw}


\paragraph{Training failure recovery.}
Existing systems reduce recovery overheads by making checkpoints
cheaper~\cite{checkfreq,bytecheckpoint,gemini,flowcheck,checkmate},
continuing training on the surviving nodes~\cite{bamboo,recycle,oobleck}, or
preparing a warm standby~\cite{trainmover,bytedance}~(\Cref{sec:bg:breakdown}).
Beyond these, GoCkpt updates a snapshot by replaying gradients on the
CPU~\cite{gockpt}, and JIT Checkpointing and FlashRecovery restore the lost
state from a surviving data-parallel replica~\cite{jit,flashrecovery}.
All of these systems still restart the job, move the training state to the
replacement, or train at reduced capacity.
\sysname builds on the gradient mirroring of FlowCheck and Checkmate, but
applies the gradients on a hot standby that takes over without a restart or
a restore.

\paragraph{Standby provisioning.}
Training clusters keep spare nodes to replace failed ones, and prior
work has studied their placement within network segments~\cite{hpn} and
the sizing of spare pools from historical failure
rates~\cite{bytedance,sparing}.
\sysname complements these approaches by keeping the standbys synchronized with
the training job rather than leaving them idle.

\paragraph{Undoing updates.} \sysname builds on work that reverses optimizer
updates after they have been applied.
Hyperparameter optimization and machine unlearning reverse past updates to
retrace training or to remove the influence of selected
data~\cite{reversible-learning,amnesiac,unrolling,rewind,descend-rewind}.
Swift undoes a partially applied update on the surviving workers after a
failure~\cite{swift}, but its undo is approximate~\cite{goldberg}, and the
replacement still receives the state from a surviving replica.
\sysname makes the undo bit-exact by recording how far the algebraic inverse
lands from the original value of each element.


\paragraph{Network mirroring and connection migration.} \sysname copies RDMA
traffic to a second receiver and moves one end of a connection to another
node, and prior work has studied both.
For copying, MC-RDMA builds reliable multicast through in-switch replication
with ACK merging~\cite{mcrdma}.
On the BlueField-3 DPA, Khalilov~\etal offload bandwidth-optimal broadcast and
all-gather~\cite{khalilov}, and SDR-RDMA implements loss recovery for RDMA in
software~\cite{sdrrdma}.
\sysname also forwards gradients on the DPA, with a forwarding path designed
around the DPA's limited memory bandwidth~\cite{benchbf3}, and it needs only ordinary forwarding from the
switches.
For moving a connection, MigrOS migrates live RDMA connections but requires
changes to the RDMA protocol~\cite{migros}.
\sysname instead has the failed node's neighbors open new connections to the
standby, which leaves the protocol unchanged.

\section{Conclusion}
\label{sec:conclusion}

Existing failure recovery for large-scale training restores a checkpoint
and restarts the job, leaving every GPU idle.
\sysname instead keeps the standby nodes that operators already provision
in sync with the job and fails over to them.
It mirrors reduced gradients on SmartNICs, undoes the interrupted step
exactly, and swaps in the standby by repairing only the failed node's
connections.
\sysname recovers 3.2--38$\times$ faster than six
existing systems, with less than 4\% overhead.

\section*{Acknowledgments}

This work was supported in part by Tufts University. This work used GPU resources at Amazon Web Services (AWS) through allocation CIS261552 from the Advanced Cyberinfrastructure Coordination Ecosystem: Services \& Support (ACCESS) program, which is supported by U.S. National Science Foundation grants \#2138259, \#2138286, \#2138307, \#2137603, and \#2138296.

\printbibliography


\end{document}